\documentclass[aps,prd,twocolumn,
superscriptaddress]{revtex4-2}
\usepackage{graphicx}	
\usepackage{amssymb}
\usepackage{amsmath}
\usepackage{dcolumn}
\usepackage{xcolor}
\usepackage{subfigure, rotating, bm, array}
\usepackage[pagebackref=false, colorlinks=true]{hyperref}
\hypersetup{
linkcolor=blue,    
citecolor=blue,     
urlcolor=blue}

\begin{document}
\title{Quasinormal mode stability for a class of non-vacuum spacetimes}
\author{Ashok B. Joshi}
\email{gen.rel.joshi@gmail.com}
\affiliation{International Centre for Space and Cosmology, School of Arts and Sciences, Ahmedabad University, Ahmedabad-380009 (Guj), India.}
\affiliation{PDPIAS,
Charotar University of Science and Technology, Anand- 388421 (Guj), India.}
\author{Parth C. Varasani}
\email{varasaniparth2014@gmail.com}
\affiliation{International Centre for Space and Cosmology, School of Arts and Sciences, Ahmedabad University, Ahmedabad-380009 (Guj), India.}
\author{Pankaj S. Joshi}
\email{psjcosmos@gmail.com}
\affiliation{International Centre for Space and Cosmology, School of Arts and Sciences, Ahmedabad University, Ahmedabad-380009 (Guj), India.}
\date{\today}

\begin{abstract}
In this paper, we propose a new spherically symmetric class of null singularity spacetimes by generalizing the mass function given in Joshi et al (\textcolor{blue}{Phys. Rev. D \textbf{102}, no.2, 024022}). We investigate the mode stability of this class of null singularity spacetimes, JNW, JMN-1, JMN-2, comparing them with the Schwarzschild spacetime. We examine the ringdown profile under axial (odd) gravitational perturbations with suitable boundary conditions. We employ the Prony method for extracting the quasinormal mode frequencies. Within the axial sector, for $\ell=2$ and the parameter values studied, the time-domain evolutions show no growing modes when appropriate boundary conditions are imposed, which supports the linear stability of these backgrounds under odd-parity perturbations.

\bigskip
$\boldsymbol{key words}$ : Null singularity, Quasinormal mode.
\end{abstract}

\maketitle
\section{Introduction}
The singularity theorems of general relativity establish that spacetime singularities form generically in gravitational collapse, but they say nothing about whether these singularities are hidden behind an event horizon. The cosmic censorship conjecture asserts that they are. However, a significantly large work on the gravitational collapse of physically realistic matter clouds has shown that, depending on the initial conditions such as the density and pressure profiles for the collapsing cloud, the end state can instead be a naked singularity, i.e.\ one that is visible to outside observers~\cite{Joshi:2011zm,Karlovini:2001fc,Joshi:2014,Choquet,Christodoulou}. Among the equilibrium end states obtained in this way, the JMN-1~\cite{Joshi:2011zm} and JMN-2~\cite{Joshi:2014} spacetimes are interior solutions with a central singularity, supported by an anisotropic and a perfect fluid respectively, and matched to a Schwarzschild exterior at a finite radius. On the other hand, the Janis-Newman-Winicour (JNW) solution~\cite{Janis:1968zz} is an exact, asymptotically flat spacetime sourced by a massless scalar field, with a timelike naked singularity.

The causal character of the singularity is an essential part of this picture. In addition to timelike naked singularities, gravitational collapse can produce \emph{null} singularities. In a previous work~\cite{Joshi:2020tlq}, we constructed a static, spherically symmetric, asymptotically flat spacetime whose central singularity lies at infinite tortoise distance and is therefore null and infinitely redshifted\cite{Joshi:2023ugm,Joshi:2024kqd}. Weak null singularities are also generically expected inside rotating and charged black holes, along the Cauchy horizon, where the metric remains continuous although curvature diverges~\cite{Poisson:1990eh,Ori:1991zz,Ori:1992zz,Ori:1995qb,Luk:2015pay,Dafermos2003,DafermosLuk2025,Brady1999}. Null singularities therefore lie at the interface between naked singularities and black-hole interiors. This makes it important to understand whether such geometries are dynamically stable and viable.

Interest in these questions has been sharpened by horizon-scale observations. The Event Horizon Telescope images of Sgr~A$^*$ have been compared with naked-singularity models, and JMN-1 was found to be a viable candidate for the Galactic Centre within current uncertainties~\cite{EventHorizonTelescope:2022xqj}. Shadows, lensing and particle dynamics of JMN-type and JNW spacetimes have been studied extensively~\cite{Shaikh:2018kiz,Joshi:2020tlq,Bambhaniya:2019pbr,Bambhaniya:2021jum,Virbhadra:2002ju}, and some of these geometries can mimic a black-hole shadow. Images alone, however, may not be able to discriminate between black holes and horizonless compact objects. The ringdown of perturbed compact objects, characterised by their quasinormal modes (QNMs), provides a complementary and largely independent probe of the near-centre geometry~\cite{Kokkotas:1999bd,Berti:2009kk}. Horizonless objects can leave distinctive imprints on the ringdown, such as long-lived modes and echoes, because waves are no longer absorbed at a horizon~\cite{cardoso_PRL_2016,pani_PRD_2009,Chowdhury:2020,Sharma}.

Any candidate alternative to a black hole must, at minimum, be linearly stable. Perturbative stability of black holes goes back to the classic work of Regge and Wheeler and of Vishveshwara~\cite{Regge:1957td,Vishveshwara:1970cc}, with covariant formulations developed  later~\cite{Gerlach:1979rw,Martel:2005ir}. For naked singularities, perturbations have been analyzed for negative-mass Schwarzschild and related geometries~\cite{Gibbons}, for odd-parity perturbations of collapsing clouds~\cite{Iguchi:1998qn}, for scalar perturbations in JNW geometry ~\cite{Sadhu}, for JMN-1 spacetime within the parameter range of $2/3 \leq M_0 \leq 4/5$ ~\cite{Shaikh:2026} and other horizonless spacetimes~\cite{Dotti}. Two issues here make the problem more subtle than that for black holes. First, the background is non-vacuum. The perturbation of the matter sector must therefore be specified consistently, and for an anisotropic fluid this requires an assumption about how the anisotropy direction responds to the perturbation~\cite{Karlovini:2001fc,Khamesra:2014gna,Ishibashi:2011ws,Guha:2020fjx}.Second, the singularity is part of the boundary of the spacetime, so the evolution is not fixed until the behavior of the perturbation there is specified. When the singularity is timelike, this boundary condition must be chosen on physical grounds, for example by requiring finite energy or a unique self-adjoint dynamics~\cite{Wald:1980,HorowitzMarolf:1995,IshibashiWald:2003}.

The paper is organized as follows. In Sect.~II we introduce the new class of null-singularity spacetimes and review the JNW, JMN-1, and JMN-2 geometries. In Sect.~III we derive the perturbed energy--momentum tensor and the master equation for axial perturbations. Section~IV discusses the matching conditions at the boundary of the JMN interiors. In Sect.~V we derive the boundary conditions at the singularity for each spacetime. Section~VI presents the time-domain evolution, the extracted QNM frequencies, and the late-time behavior. We summarize our results in Sec.~VII. Throughout, we use units with $c=1$ and $\kappa=8\pi G=1$.

\section{The Spacetimes}\label{sec:2}
\subsection{Asymptotically flat spacetime}
\subsubsection{Null singularity spacetime}
The line element of a spherically symmetric, static, asymptotically flat spacetime with the condition $g_{tt}g_{rr}=-1$, can be written as
\begin{equation}
ds^2=-f(r)dt^2+\frac{dr^2}{g(r)}+z(r)d\Omega^2\,\, .
\label{genspt}
\end{equation}
Here, $d\Omega^2 = (d\theta^2+\sin^2\theta~d\phi^2)$, $z(r)=r^2$, $f(r) = g(r) = \left(1-\frac{ 2\mathcal{J}(r)}{r}\right)$
and $\mathcal{J}(r)$ is the mass function. The energy-momentum tensor for the above spacetime is
\begin{equation}
    \rho=-P_{r}= \frac{2\mathcal{J}'(r)}{r^{2}} \hspace{1.0cm} P_t = P_{\theta}=P_{\phi} = -\frac{\mathcal{J}''(r)}{r}
\end{equation}
Here, $\rho$, $P_r$, and $P_t$ are density, radial pressure and tangential pressure respectively. The spacetime satisfies the weak, strong, and null energy conditions if it must satisfy at least the primary conditions $\mathcal{J}(r)>0$, $\forall r$, $\mathcal{J}'(r)>0$, and $\mathcal{J}''(r)<0$.
It can be verified that, if $r^{\star}\rightarrow -\infty$ for $r\rightarrow 0$, then the singularity at $r=0$ is a null singularity \cite{Dey:2020bgo}. Therefore, the functional form of $r^{\star}(r)$ is very important in understanding the nature of the singularity. Since $r^{\star}= \int\frac{dr}{f(r)}$, the nature of singularity depends on the functional form of $f(r)$ near $r=0$. From the above analysis,
\begin{eqnarray}
\lim_{r\to 0}\int\frac{dr}{f(r)} &\to & -\infty\,\, ,\nonumber
\label{nullcon}
\end{eqnarray}
In the paper \cite{Joshi:2020tlq}, we use the mass function,
\begin{equation}
    \mathcal{J}(r) = \frac{M}{2}\left(\frac{r}{(r+M)}+ \frac{r^{2}}{(r+M)^{2}}\right)
\end{equation}
Now we extend the functional form of the mass function which is finite at $r \to \infty$ and zero at $r\to 0$. Hence, the series expansion gives,
\begin{eqnarray}
    \mathcal{J}(r) = \frac{M}{n} \left[\frac{r}{(r+\frac{2M}{n})}+\frac{r^{2}}{(r+\frac{2M}{n})^{2}}+... +\frac{r^{n}}{(r+\frac{2M}{n})^{n}}\right]\nonumber\\
   = \frac{M}{n} \sum_{m=1}^{n} \frac{r^{m}}{(r+\frac{2M}{n})^{m}}.
\end{eqnarray}
Where, $n \in \mathbb{Z}$. Using the above mass function,
\begin{equation}\label{eq_metricfunction}
f(r)= \left(1+\frac{2M}{n r}\right)^{-n}~.
\end{equation}
Here, the above given $f(r)$ is for the new class of null singularity  spacetime when we consider $n\geq2$. Depending on the value of $n$, the metric $f(r) = g(r) = \left(1+\frac{2M}{nr}\right)^{-n}$ reproduces several well-known spacetimes, as listed in Table~\ref{table:1}. For a special case, if we consider $n\to\infty$, $f(r) = e^{-\frac{2M}{r}}$.
The parameter $M$ is the ADM mass of spacetime. The other important property of a spacetime that one needs to verify is the ADM mass of the spacetime. The ADM mass of a spacetime can be written as
\begin{equation}
    M_{ADM} = - \frac{1}{8\pi} \lim_{S \to \infty} \oint_S \left(\mathbb{K}-\mathbb{K}_0\right) \sqrt{\sigma}  d^2\theta\,\, ,
\label{ADM1}
\end{equation}
where $S$ is the bounded two-surface. $\mathbb{K}$ is the extrinsic curvature of the two-surface $S$ embedded in the spacelike hypersurface $\Sigma$, $\mathbb{K}_0$ is the extrinsic curvature of the two-surface ($S$) embedded in flat space and the infinitesimal area of the two-surface is written as $\sqrt{\sigma}d^2\theta = r^2\sin\theta d\theta d\phi$, where $\sigma$ is the determinant of the induced metric on the two-surface $S$. The expression of the extrinsic curvature ($K$) for the spacetime written in Eq.~(\ref{genspt}) is,
\begin{equation}
\mathbb{K}=\frac{2}{r\left(1+\frac{2M}{n r}\right)^{\frac{n}{2}}}\,\, ,
\end{equation}
where for flat spacetime $\mathbb{K}_0 = \frac2r$. Therefore, the ADM mass of the spacetime can be written as
\begin{eqnarray}
M_{ADM}= \lim_{r \to \infty}\left[r-r\left(1+\frac{2M}{n r}\right)^{-\frac{n}{2}}\right]&=&M\,\, , for~ n \neq 0\nonumber\\
\end{eqnarray}
Therefore, the spacetime in Eq.~(\ref{genspt}) can extend to infinity when $n\neq0$ and it is asymptotically flat. The spacetime has a curvature singularity at $r=0$, where, $R_{\mu \nu \rho \sigma}R^{\mu \nu \rho \sigma} \to \infty$ and Ricci scalar $\mathcal{R} \to \infty$. The absence of an event horizon for $n\geq2$ indicates that the singularity is not covered by trapped surfaces.  The observer at infinity observes the gravitational red-shift,
\begin{equation}
    Z = \left(1+\frac{2M}{n r_{e}}\right)^{n/2} -1.
\end{equation}
Where, $r_{e}$ is the radius of emission. Hence, $\forall n\geq2$, $r_{e}\to0$ gives $Z\to\infty$. Therefore, here we can state that for $n\geq2$, spacetime singularities are infinitely red-shifted. 

\begin{table}[h!]
\caption{Spacetimes obtained from the metric (\ref{eq_metricfunction}) for different values of $n$.}
\label{table:1}
\begin{tabular}{ccccc}
	\hline \hline 
	\rule[-1ex]{0pt}{3.5ex} ~$n$ ~&~ Spacetime \\
	\hline
	\rule[-1ex]{0pt}{3.5ex} ~$n\geq2.0$ ~&~ Null singularity solution \\ 
	\rule[-1ex]{0pt}{3.5ex} ~$1.0$ ~&~ Newtonian approx solution \\  
	\rule[-1ex]{0pt}{3.5ex} ~$0.0$ ~&~ Minkowski solution \\ 
	\rule[-1ex]{0pt}{3.5ex} ~$-1.0$ ~&~   Schwarzschild solution \\ 
	\rule[-1ex]{0pt}{3.5ex} ~$-2.0$ ~&~ Extremal Reissner-Nordström solution\\  
	\hline \hline 
\end{tabular} 
\end{table}

The position of the photon sphere lies at the radius,
\begin{equation}
r_{ph}= M -\frac{2M}{n}.
\end{equation}
Hence, from the above, we can state that for $n=2$, the photon sphere radius is zero or the photon sphere is absent in the spacetime. This case, $n=2$, is already discussed in \cite{Joshi:2020tlq}. However, for $0<n<2$ the value of $r_{ph}$ is negative, which may indicate the absence of a photon sphere. For $n<0$, a photon sphere is present. The strong, weak and null energy conditions are satisfied for $n= -1$, $-2$, and $n>0$.

In addition to the usual mass parameter, the spacetime contains an additional parameter $n$. 
In particular, different values of $n$ correspond to different radial profiles of the effective energy density (and associated pressures), thereby characterizing distinct classes of matter configurations.

Consequently, spacetime geometry is not uniquely determined by mass alone; it is also shaped by how matter is distributed. Variations in $n$ lead to modifications in the metric functions, which in turn affect key physical and observational properties such as horizon structure, geodesic motion, stability of perturbations, and potentially observable signatures (e.g., quasi-normal mode spectra or shadow features). Thus, $n$ serves as a parameter that interpolates between different matter profiles and their corresponding geometries, rather than introducing a new independent degree of freedom beyond the matter sector.

\subsubsection{JNW spacetime}
The line element of the Janis--Newman--Winicour (JNW) spacetime is given by
\begin{eqnarray}
 ds^2 = -\left(1-\frac{b}{r}\right)^\gamma dt^2
 + \left(1-\frac{b}{r}\right)^{-\gamma}dr^2
 +\nonumber \\ r^2\left(1-\frac{b}{r}\right)^{1-\gamma}d\Omega^2,
\end{eqnarray}
where \(b=2\sqrt{M^2+q^2}\), \(\gamma=2M/b\), \(M\) is the ADM mass, and \(q\) is the scalar charge. The dimensionless parameter \(\gamma\) lies in the range \(0<\gamma\leq 1\). The JNW solution is an exact, static, spherically symmetric solution of the Einstein equations minimally coupled to a massless scalar field \cite{Janis:1968zz}. In the limiting case \(\gamma=1\) (or \(q=0\)), the JNW metric reduces to the Schwarzschild black hole spacetime. However, for \(0<\gamma<1\), the surface \(r=b\) represents a naked curvature singularity, which is not covered by an event horizon. The JNW spacetime is asymptotically flat and has a timelike naked singularity at \(r=b\).

The matter source of the JNW geometry is a massless scalar field rather than an anisotropic perfect fluid. The corresponding scalar field can be expressed as
\begin{eqnarray}
\phi(r)=\frac{q}{b}\ln\left(1-\frac{b}{r}\right),
\end{eqnarray}
with the normalization convention adopted in the Einstein--scalar field action. The JNW solution has been extensively investigated in the context of gravitational lensing, particle motion, and the observational signatures of naked singularities. In particular, its photon-sphere structure and gravitational lensing properties provide important possibilities for distinguishing naked singularities from black holes \cite{Janis:1968zz,Virbhadra:1997ie,Virbhadra:1997,Virbhadra:2002ju}. The existence of a photon sphere depends on the parameter \(\gamma\): it exists outside the singularity for \(\gamma>1/2\), whereas no photon sphere exists for \(0<\gamma\leq 1/2\). These properties make the JNW spacetime an interesting candidate for investigating the strong-field gravitational effects and observational signatures of compact objects.

\subsection{Finite boundary spacetime}\label{sec:3}
We consider a static and spherically symmetric spacetime consisting of an interior region containing a curvature singularity and an exterior Schwarzschild vacuum region. The two geometries are matched at a finite radius $R_b$, resulting in an asymptotically flat spacetime. Here, a finite-boundary spacetime means a spacetime region whose interior solution is defined only up to a finite radius.

\subsubsection{JMN type I spacetime}
The line element of the JMN1 spacetime,
\begin{eqnarray}
 ds^2=-(1-M_0) \left(\frac{r}{R_b}\right)^\frac{M_0}{1-M_0}dt^2 + \frac{dr^2}{1-M_0} + r^2d\Omega^2\,\, \nonumber,
\end{eqnarray}
where the dimensionless parameter $M_0$ should be $0<M_0<1$ and $R_b$ is the boundary radius of the JMN1 spacetime that matches the external Schwarzschild spacetime. It is demonstrated in \cite{Joshi:2011zm} that JMN1 spacetime can form as an endstate of the gravitational collapse of an anisotropic matter fluid in asymptotic time. At the coordinate center, this spacetime has a null singularity for $M_{0}>2/3$ and a timelike singularity when $M_{0}<2/3$ \cite{Bambhaniya:2021jum}. The matter configuration in JMN1 is an anisotropic fluid solution of Einstein equations, where the energy density and pressures can be expressed as
\begin{eqnarray}
\overline{\rho} = \frac{M_0}{r^2},\,\, \overline{P}_{r} = 0,\,\, \overline{P}_t = \frac{M_0^2}{4(1-M_0)r^2}\,\, .
\end{eqnarray} 
According to the EHT publication \cite{EventHorizonTelescope:2022xqj}, JMN1 spacetime is a potential candidate for the galactic center, or a good black hole mimicker. There is a significant amount of literature discussing particle motions \cite{Bambhaniya:2019pbr} in the JMN1 spacetime and the shadow they cast \cite{Joshi:2020tlq}, and it is demonstrated that these findings are critical for understanding the distinguishing observable signatures of black holes and other compact objects.

\subsubsection{JMN type II spacetime}
The line element of the JMN-2 spacetime is given by
\begin{eqnarray}
ds^2 = -\frac{(A-B)^2}{16\lambda^2(2-\lambda^2)}
dt^2 +(2-\lambda^2)dr^2+r^2d\Omega^2,
\end{eqnarray}
where, 
\begin{equation}
    A = (1+\lambda)^2
\left(\frac{r}{R_b}\right)^{1-\lambda}, \qquad B = (1-\lambda)^2
\left(\frac{r}{R_b}\right)^{1+\lambda} \nonumber
\end{equation}
where the dimensionless parameter $\lambda$ lies in the range $0\leq\lambda<1$, and $R_b$ represents the boundary radius of the JMN-2 spacetime, which is smoothly matched to an exterior Schwarzschild spacetime. The JMN-2 spacetime represents an equilibrium end state of gravitational collapse of a spherical matter cloud with non-vanishing isotropic pressure \cite{Joshi:2014}. In contrast to the JMN-1 spacetime, which is supported by an anisotropic fluid with vanishing radial pressure, the JMN-2 solution is supported by a perfect fluid with isotropic pressure. For convenience, the parameter $\lambda$ can be replaced by the dimensionless parameter $M_0$, defined as
\begin{eqnarray}
M_0=\frac{1-\lambda^2}{2-\lambda^2}.
\end{eqnarray}
The matter configuration in the JMN-2 spacetime is described by an isotropic perfect fluid, for which the energy density and pressure are given by
\begin{eqnarray}
\overline{\rho} &=& \frac{1-\lambda^2}{(2-\lambda^2)r^2},
\nonumber\\
\overline{P}_r &=& \overline{P}_t=\overline{P}
\nonumber\\
&=&\frac{(1-\lambda^2)^2}{(2-\lambda^2)r^2}
\frac{1-(r/R_b)^{2\lambda}}
{(1+\lambda)^2-(1-\lambda)^2(r/R_b)^{2\lambda}}.
\end{eqnarray}
Both energy density and pressure diverge at the central singularity, whereas pressure vanishes at the boundary $r=R_b$, allowing the interior solution to fit smoothly with the exterior Schwarzschild geometry. The total Schwarzschild mass is related to the boundary radius through $M=M_0R_b/2$. The JMN-2 spacetime possesses a timelike naked singularity at the coordinate center $r=0$, and no trapped surface is formed in this configuration \cite{Bambhaniya:2019pbr}. Several studies have investigated particle motion, accretion disk properties, gravitational lensing, and the shadow cast by JMN-type naked singularity spacetimes \cite{Joshi:2014,Bambhaniya:2019pbr,Shaikh:2018kiz}, which provide a useful framework for exploring observational distinctions between black holes and naked singularities.

\section{Perturbations}
\label{sec:4}
We will examine the behavior of these spacetimes under small linear order 
perturbations $(h_{\mu\nu})$, where we have assumed 
$|h_{\mu\nu}|/|\overline{g}_{\mu\nu}| \ll 1$. The perturbed spacetime metric 
$(g_{\mu\nu})$ is given by,
\begin{equation}
    g_{\mu\nu} = \overline{g}_{\mu\nu} + h_{\mu\nu},
\end{equation}
where $\overline{g}_{\mu\nu}$ is the static background metric and an overline 
above any quantity henceforth denotes a background value. For the 
spherically symmetric background metric of the form $M_2 \times S^2$, where $M_2$ is a 2-dimensional Lorentzian manifold, perturbations can be expanded using a basis of scalar, vector and rank-2 tensor spherical harmonics on $S^2$, which separates the angular dependence, and modes with different $(\ell,m)$ do not couple in linear order. Under parity, $(\theta,\phi)\to(\pi-\theta,\phi+\pi)$, even (polar) modes pick up a factor $(-1)^\ell$ and odd (axial) modes a factor $(-1)^{\ell+1}$, and the two sets also decouple. In this work, we examine the perturbation using the Regge-Wheeler gauge \cite{Regge:1957td}.

The evolution of these perturbations is governed by the linearized Einstein field equations,
\begin{equation}\label{EFE}
    \delta G_{\mu\nu} = \kappa\, \delta T_{\mu\nu},
\end{equation}
where, $\delta T_{\mu\nu}$ is the first-order change of the energy--momentum tensor. Only first-order terms in $h_{\mu\nu}$,
\begin{equation}\label{Pert_EFE}
    \delta G_{\mu\nu} = \delta R_{\mu\nu} 
    - \frac{1}{2}\left[\overline{g}_{\mu\nu}\,\delta R 
    + \overline{R}\, h_{\mu\nu}\right].
\end{equation}
In linear axial perturbation $\delta R=0$, which is a scalar, it can only be expanded in the even-parity harmonics $Y_{\ell m}$, and an odd-parity mode cannot excite it. Hence,
\begin{equation}\label{OddPert_EFE}
    \delta R_{\mu\nu} 
    - \frac{1}{2} \overline{R}\, h_{\mu\nu} = \kappa\, \delta T_{\mu\nu}.
\end{equation}
The linear-order perturbed Ricci tensor for axial perturbation is given as follows,
\begin{equation}\label{deltaRicci}
    \delta R_{\mu\nu} = \partial_\rho (\delta\Gamma^\rho_{\ \mu\nu}) + \overline{\Gamma}^\rho_{\ \rho\lambda} \delta\Gamma^\lambda_{\ \mu\nu}
    - 2\,\overline{\Gamma}^{\rho}_{\lambda(\mu}\,
\delta\Gamma^{\lambda}_{\nu)\rho}.
\end{equation}

\subsection{Regge-Wheeler Gauge}
A general odd-parity metric perturbation
involves three functions: $h_0(t,r)$, $h_1(t,r)$, and $h_2(t,r)$. 
Under a gauge transformation generated by an odd-parity vector 
$\xi_A = \Lambda(t,r) S_A^{\ell m}$, these transform as
\begin{equation}
    h_0 \to h_0 - \partial_t \Lambda, \qquad
    h_1 \to h_1 - \partial_r \Lambda + \frac{2}{r}\Lambda, \qquad
    h_2 \to h_2 - 2\Lambda.
\end{equation}
For $\ell\geq2$ the Regge--Wheeler gauge is fixed by $\Lambda=h_2/2$, which sets $h_2=0$~\cite{Regge:1957td}. (For $\ell=1$ the tensor $\hat\nabla_{(A}S_{B)}$ vanishes identically and $h_2$ does not exist.) We use the odd-parity vector harmonic $S_A=\epsilon_A^{\ \,B}\,\partial_B Y_{\ell m}$, where $\epsilon_{AB}$ is the Levi-Civita tensor of the unit sphere ($\epsilon_{\theta\phi}=\sin\theta$), so that
\begin{equation}
    S_\theta=\frac{1}{\sin\theta}\,\partial_\phi Y_{\ell m},\qquad
    S_\phi=-\sin\theta\,\partial_\theta Y_{\ell m}.
\end{equation}
Because the background is spherically symmetric, the results do not depend on $m$, and we take $m=0$. Then $S_\theta=0$ and, dropping the normalisation constant of $Y_{\ell 0}$, the $\phi$-component is
\begin{equation}
    S_\phi\equiv S_\ell(\theta)=-\sin\theta\,\partial_\theta P_\ell(\cos\theta)
    =\sin^2\theta\,\frac{dP_\ell(x)}{dx}\bigg|_{x=\cos\theta},
\end{equation}
where $P_\ell$ is the Legendre polynomial of order $\ell$. The only non-zero components of the odd-parity perturbation are then
\begin{equation}
    h_{t\phi}=h_0(t,r)\,S_\ell(\theta),\qquad h_{r\phi}=h_1(t,r)\,S_\ell(\theta).
\end{equation}

\subsection{Perturbed Energy-Momentum Tensor}
We are dealing with odd (axial) perturbations on a non-vacuum background, 
so the variation $\delta T_{\mu\nu}$ depends on the matter distribution 
in spacetime \cite{Karlovini:2001fc}. For an anisotropic fluid, the 
background energy-momentum tensor is
\begin{equation}
    \overline{T}_{\mu\nu} = (\overline{\rho} + \overline{P}_{t})
    \overline{u}_\mu \overline{u}_\nu 
    + \overline{P}_{t}\,\overline{g}_{\mu\nu} 
    + (\overline{P}_{r} - \overline{P}_{t})
    \overline{\zeta}_\mu \overline{\zeta}_\nu,
\end{equation}
where the timelike four-velocity satisfies 
$\overline{u}^\mu\overline{u}_\mu = -1$, the radial unit vector satisfies 
$\overline{\zeta}^\mu\overline{\zeta}_\mu = +1$, and these are mutually 
orthogonal: $\overline{u}^\mu\overline{\zeta}_\mu = 0$. Here, $\overline{\rho}$ is the energy density, $\overline{P}_{r}$ the radial pressure, and $\overline{P}_{t}$ the tangential pressure of the background fluid. Perturbing the 
fluid variables to first order,
\begin{eqnarray}
    u^\mu \to \overline{u}^\mu + \delta u^\mu, \qquad 
    \zeta^\mu \to \overline{\zeta}^\mu + \delta\zeta^\mu, \\
    \rho \to \overline{\rho} + \delta\rho, \qquad 
    \overline{P}_{r} \to \overline{P}_{r} + \delta {P}_{r}, \\
    \overline{P}_{t} \to \overline{P}_{t} + \delta {P}_{t}.
\end{eqnarray}
For axial (odd-parity) modes, scalar quantities do not change at the linear order, because
$\delta\rho$, $\delta {P}_{r}$, and $\delta {P}_{t}$ are even-parity scalars. 
Hence, $\delta\rho = \delta {P}_{r} = \delta {P}_{t} = 0$. The perturbed 
energy-momentum tensor then reduces to
\begin{eqnarray}
    \delta T_{\mu\nu} &=& 
    (\overline{\rho} + \overline{P}_{t})
    \left(\delta u_\mu\,\overline{u}_\nu 
    + \overline{u}_\mu\,\delta u_\nu\right) 
    + \overline{P}_{t}\, h_{\mu\nu} \nonumber \\
    &+& (\overline{P}_{r} - \overline{P}_{t})
    \left(\delta\zeta_\mu\,\overline{\zeta}_\nu 
    + \overline{\zeta}_\mu\,\delta\zeta_\nu\right).
\end{eqnarray}
Here, $\delta u_\mu$ and $\delta\zeta_\mu$ are the changes of the covariant components. For a static spacetime given in Eq. (\ref{genspt}), the background fluid frame vectors in the comoving coordinates are
\begin{equation}
    \overline{u}_\mu = \left(-\sqrt{f},\,0,\,0,\,0\right), \qquad
    \overline{\zeta}_\mu = \left(0,\,\frac{1}{\sqrt{g}},\,0,\,0\right),
\end{equation}
that is, $\overline{u}^\mu=(1/\sqrt{f},0,0,0)$ and $\overline{\zeta}^\mu=(0,\sqrt{g},0,0)$.

Since axial perturbations are purely angular, 
$\delta u^t = \delta u^r = 0$, and we assume that the direction of anisotropy is expected to remain unchanged under gravitational perturbations, $\delta\zeta_\mu = 0$ \cite{Ishibashi:2011ws,Khamesra:2014gna,Guha:2020fjx}. Since $\delta\zeta_\mu = 0$, the radial anisotropy term 
$(\overline{P}_{r} - \overline{P}_{t})(\delta\zeta_\mu\overline{\zeta}_\nu 
+ \overline{\zeta}_\mu\delta\zeta_\nu)$ vanishes identically. 
Therefore, the odd-parity perturbed stress-energy simplifies to
\begin{equation}
    \delta T_{\mu\nu}^{\text{odd}} = 
    (\overline{\rho} + \overline{P}_{t})
    \left(\overline{u}_\mu\,\delta u_\nu 
    + \overline{u}_\nu\,\delta u_\mu\right) 
    + \overline{P}_{t}\, h_{\mu\nu}.
\end{equation}
Since $m=0$, the $\theta$-component of the axial velocity vanishes, and the only non-zero component is,
\begin{equation}
    \delta u_\phi = U(t,r)\,S_{\ell},
\end{equation}
where $U(t,r)$ is the axial velocity perturbation amplitude. Using 
$\overline{u}_t = -\sqrt{f}$ and $\overline{u}_r = 0$, the non-zero 
components of $\delta T_{\mu\nu}$ become,
\begin{align}
    \delta T_{t\phi} &= 
    \left[-(\overline{\rho} + \overline{P}_{t})\sqrt{f}\,U(t,r) 
    + \overline{P}_{t}\, h_0(t,r)\right] S_{\ell}, 
    \label{dTtphi} \\
    \delta T_{r\phi} &= \overline{P}_{t}\, h_1(t,r)\, S_{\ell}, 
    \label{dTrphi} \\
    \delta T_{\theta\phi} &= 0. \label{dTthphi}
\end{align}
The full perturbed $T^\mu_{\ \nu}$ in matrix form is,
\begin{equation}\label{Tmunu_matrix}
    T^\mu_{\ \nu} = 
    \begin{pmatrix}
        -\overline{\rho} & 0 & 0 & 0 \\
        0 & \overline{P}_{r} & 0 & 0 \\
        0 & 0 & \overline{P}_{t} & 0 \\
        0 & 0 & 0 & \overline{P}_{t}
    \end{pmatrix}
    +
    \begin{pmatrix}
        0 & 0 & 0 & \delta T^t_{\ \phi} \\
        0 & 0 & 0 & 0 \\
        0 & 0 & 0 & 0 \\
        \delta T^\phi_{\ t} & \delta T^\phi_{\ r} & 0 & 0
    \end{pmatrix}.
\end{equation}

\subsubsection{Perturbed conservation equation}
To calculate $U(t,r)$, we use the perturbed conservation equation $\delta(\nabla_\mu T^\mu_{\ \nu})=0$. To first order it reads
\begin{align}
    \partial_\mu \delta T^\mu_{\ \nu}
    &+ \overline{\Gamma}^\mu_{\ \mu\lambda}\,\delta T^\lambda_{\ \nu}
    - \overline{\Gamma}^\lambda_{\ \mu\nu}\,\delta T^\mu_{\ \lambda} \nonumber\\
    &+ \delta\Gamma^\mu_{\ \mu\lambda}\,\overline{T}^\lambda_{\ \nu}
    - \delta\Gamma^\lambda_{\ \mu\nu}\,\overline{T}^\mu_{\ \lambda} = 0 .
    \label{cons_full}
\end{align}
For the axial sector, only the $\phi$-component contributes. 
Substituting $\delta T_{t\phi}$ from Eq.~\eqref{dTtphi} and 
working to the first order, the conservation equation gives
\begin{equation} \frac{(\overline{\rho}+\overline{P}_{t})}
{\sqrt{f}} \partial_t(U(t,r)) = 0\label{U_solution}
\end{equation}
For the harmonic time dependence, we assume $U(t,r)=\hat{U}(r)e^{-i\omega t}$. Hence,
\begin{eqnarray}
\hat{U}(r)=0, \qquad (\omega\neq 0).\label{Uzero}
\end{eqnarray}
Only the stationary mode, \(\omega=0\), corresponding to differential rotation, can have \(\hat{U}\neq 0\). This is the same result as for a perfect fluid \cite{ThorneCampolattaro:1967}. 
Substituting Eq.~(\ref{Uzero}) into Eq.~(\ref{dTtphi}), and assuming the harmonic time dependence
\begin{eqnarray}
h_0(t,r)=\hat{h}_0(r)e^{-i\omega t},
\qquad
h_1(t,r)=\hat{h}_1(r)e^{-i\omega t},
\end{eqnarray}
we obtain $\delta T_{t\varphi} = P_t\hat{h}_0 e^{-i\omega t}S_\ell$. This can be expressed as
\begin{eqnarray}
\delta T_{\mu\nu}^{\rm odd}=\overline{P}_t h_{\mu\nu}.
\end{eqnarray}
That is showing that both $\delta T_{t\phi}$ and $\delta T_{r\phi}$ are 
completely controlled by the single background quantity $\overline{P}_{t}(r)$ and the functions $\hat{h}_0(r)$, $\hat{h}_1(r)$.

\subsection{Master Wave Equation}
Substituting the Regge-Wheeler gauge conditions and 
$\delta T_{\mu\nu}^{\text{odd}}$ into the linearised Einstein 
equations \eqref{OddPert_EFE}, the independent non-trivial components are,
\begin{widetext}
    \begin{align}
    & -\frac{g}{2}\hat{h}_0'' -i\omega \left[\frac{g}{2}\hat{h}_1' +\frac{gz'}{2z}\hat{h}_1 \right]+\left(\frac{\ell (\ell +1)}{2z} -\frac{gf'z'}{2fz} \right)\hat{h}_0 +\frac{g}{4} \left(\frac{f'}{f}-\frac{g'}{g} \right)\left(i\omega\hat{h}_1+\hat{h}_0' \right) -\frac{1}{2} \overline{R}\, \hat{h}_0 =\kappa \overline{P}_{t}\, \hat{h}_0.\\
    & i\omega\left(\frac{\hat{h}_0'}{2f} -\frac{z'}{2fz}\hat{h}_0 \right) +\left[ \frac{\ell (\ell +1)}{2z} -\frac{\omega^2}{2f} -\frac{g}{4z} \left( 2z'' +\frac{g'}{g}z' +\frac{f'}{f}z' \right) \right]\hat{h}_1 -\frac{1}{2} \overline{R}\, \hat{h}_1 =\kappa  \overline{P}_{t}\, \hat{h}_1.
    \label{Eq_rphi}
\end{align}
\end{widetext}
with the algebraic constraint from the $\delta R_{\theta \phi}=0$,
\begin{equation}\label{constraint}
    \frac{i\, \omega \hat{h}_0}{f} + \frac{g}{2} \left(\frac{f'}{f}+\frac{g'}{g}\right) \, \hat{h}_1 + g\, \hat{h}_1' = 0.
\end{equation}
Defining the Modified Regge-Wheeler master variable,
\begin{equation}
    \Psi(r) = \sqrt{\frac{f(r)\,g(r)}{z(r)}}\,\hat{h}_1(r),
\end{equation}
and the tortoise coordinate $r_*$ via $dr_* = dr/\sqrt{f(r)g(r)}$, 
combining Eqs.~\eqref{Eq_rphi} and \eqref{constraint} yields 
the master wave equation,
\begin{equation}\label{RW_master}
    \frac{\partial^2\Psi}{\partial r_*^2} 
   +(\omega^2 - V(r))\,\Psi = 0,
\end{equation}
where the effective potential using the  geometric form of $\overline{R}$ and $\overline{P}_{t}$ is,
\begin{equation}\label{Veff}
    V(r) = \frac{f\left[\ell(\ell+1)-2\right]}{z} -\frac{\sqrt{fg}}{2z} \left(\sqrt{fg}\,z'\right)' +\frac{3fg(z')^2}{4z^2}.
\end{equation}
\begin{figure*}
\centering
\subfigure[Null Singularity spacetime]
{\includegraphics[width=85mm]{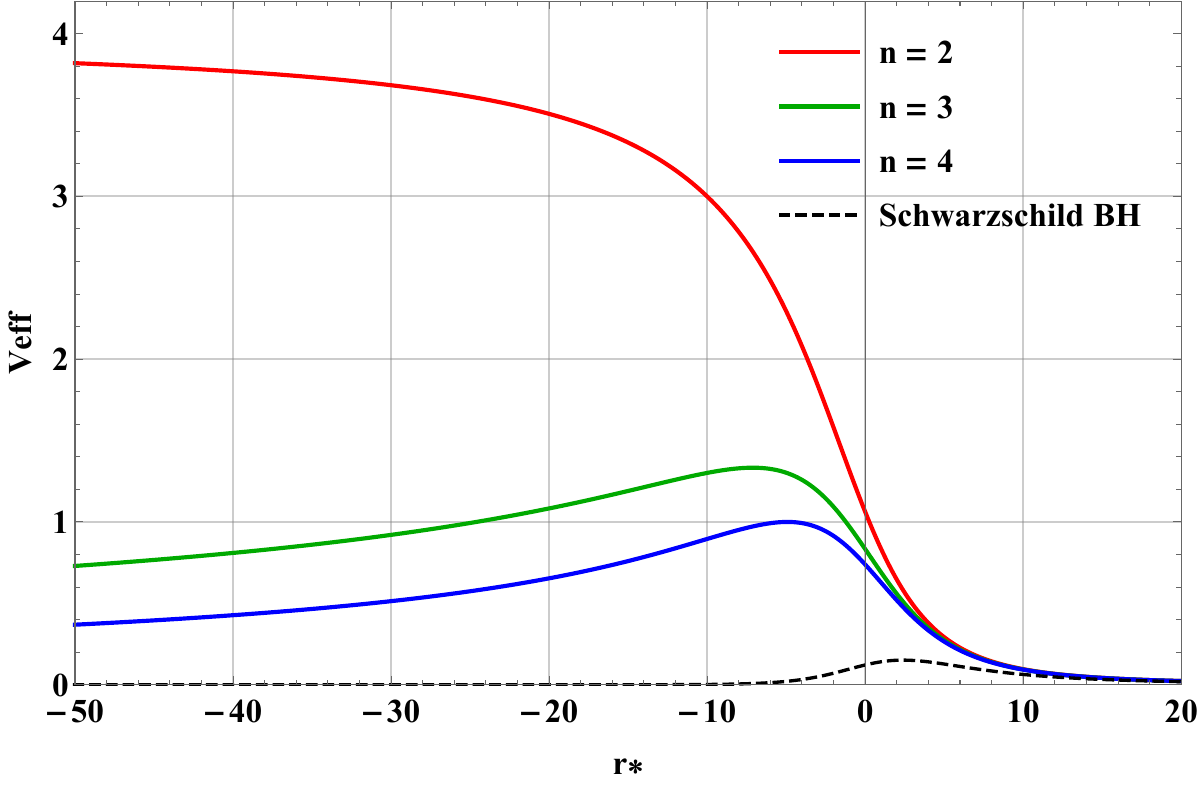}\label{fig1a}}\hspace{0.5cm}
\subfigure[JNW spacetime]
{\includegraphics[width=85mm]{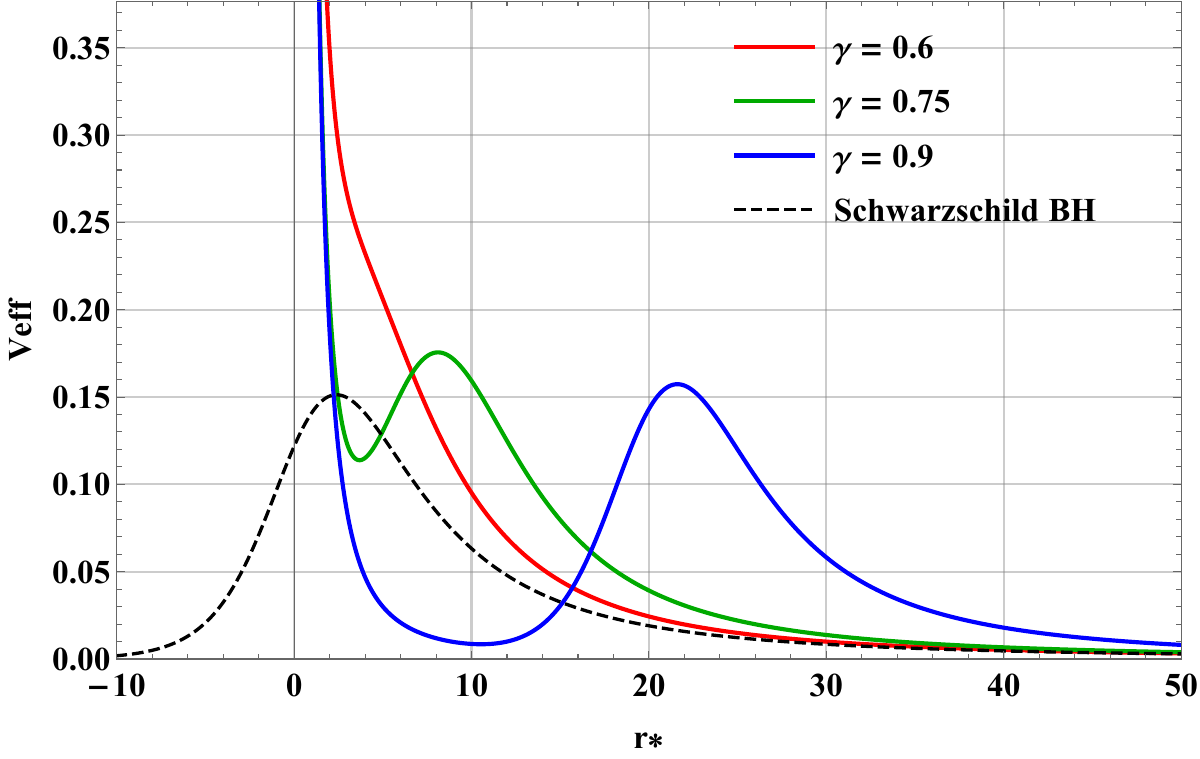}\label{fig1b}}\\
\subfigure[JMN-1 spacetime with $M_0 >2/3$]
{\includegraphics[width=85mm]{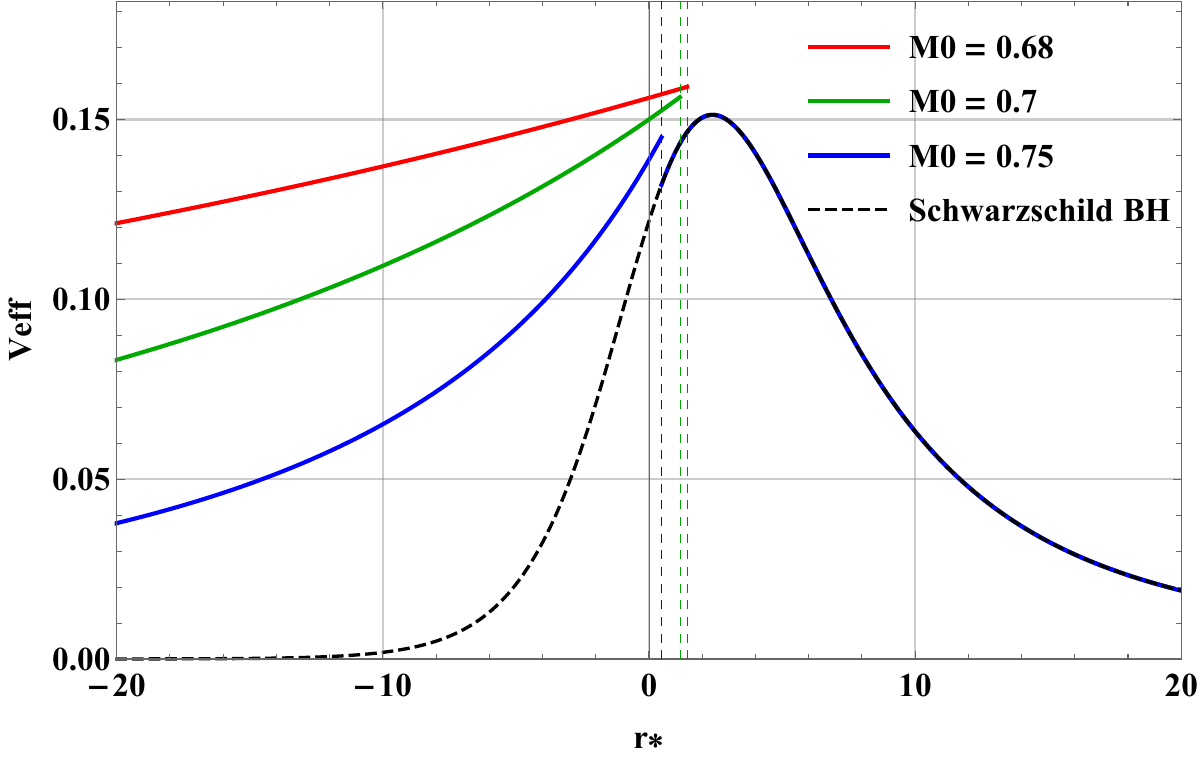}\label{fig1c}}\hspace{0.5cm}
\subfigure[JMN-1 spacetime with $M_0 <2/3$]
{\includegraphics[width=85mm]{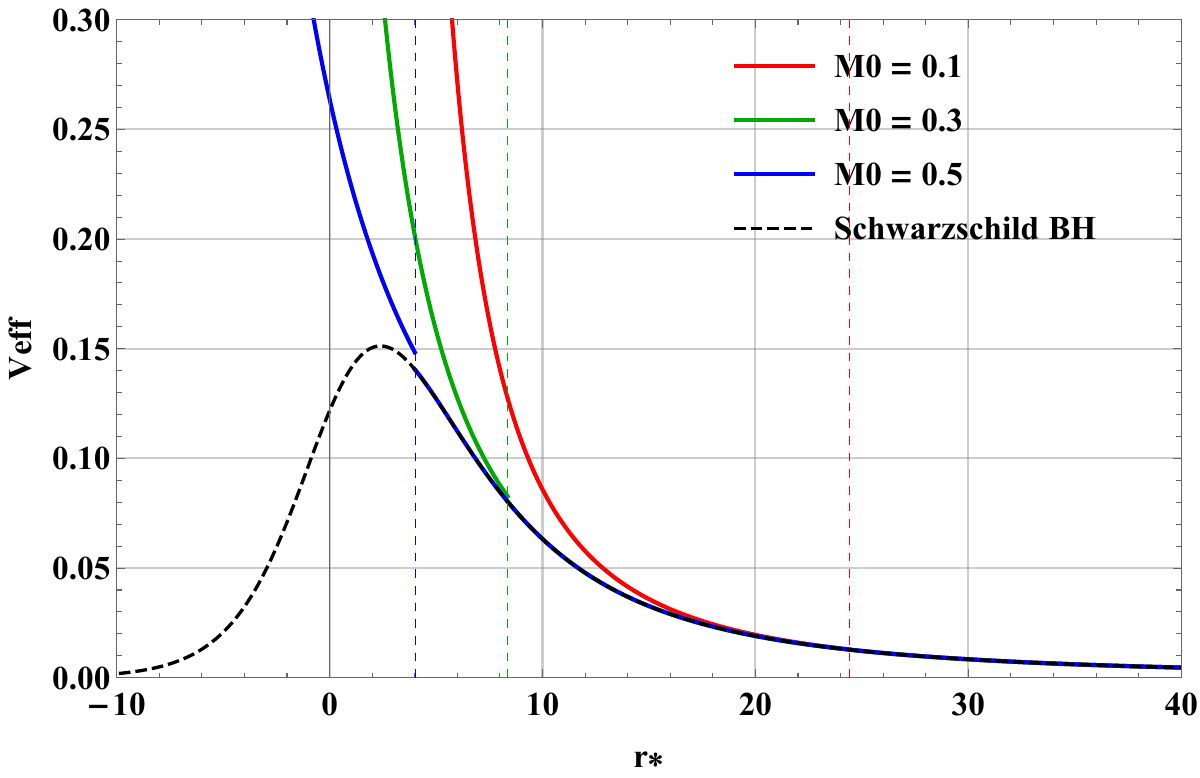}\label{fig1cn}}\\
\subfigure[JMN-2 spacetime ]
{\includegraphics[width=85mm]{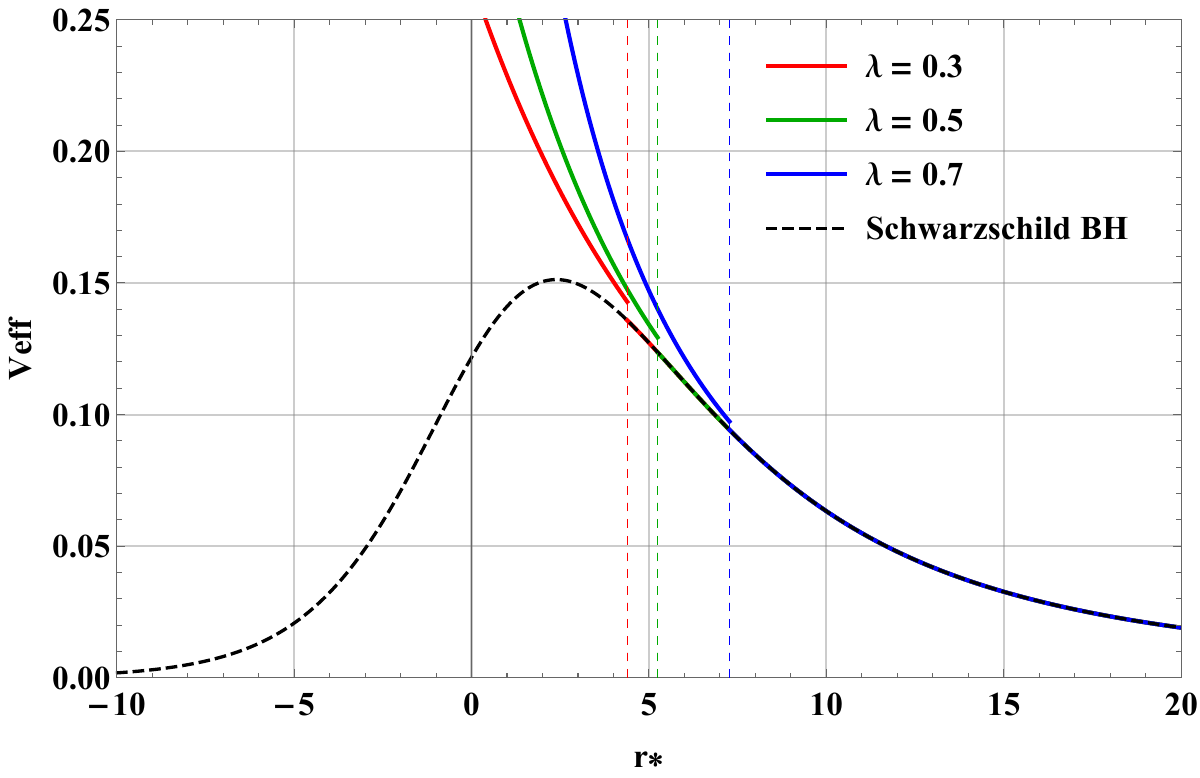}\label{fig1d}}
 \caption{Effective potentials of axial gravitational perturbations ($\ell=2$, $M=1$) versus the tortoise coordinate for (a) the null singularity with $n=2,3,4$, (b) JNW with $\gamma=0.6,0.75,0.9$, (c) JMN-1 with $M_0=0.68,0.70,0.75$, (d) JMN-1 with $M_0=0.1,0.3,0.5$, and (e) JMN-2 with $\lambda=0.3,0.5,0.7$. The dashed black curve is the Schwarzschild potential. For the null singularity and JMN-1 ($M_0>2/3$) the singularity lies at $r_*\to-\infty$, and the potential has a single barrier, except for $n=2$, where it decreases monotonically. For JNW and JMN-2 the singularity is timelike and lies at finite $r_*$, where the potential diverges as $c/r_*^2$ with $c\geq3/4$. A barrier forms only for JNW with $\gamma>\gamma_c\simeq0.671$.}\label{fig1}
\end{figure*}
The effective potential $V(r)$ generally exhibits a local maximum at a radius $r=r_0$. The location of this peak is determined by the conditions
\begin{equation}
V'(r_0)=0,
\qquad
V''(r_0)<0,
\end{equation}
which ensures that $r_0$ corresponds to a maximum of the scattering potential. This radius defines the principal potential barrier that governs the propagation of gravitational waves in spacetime. Perturbations with frequencies satisfying $\omega^2 < V(r_0)$ are predominantly reflected by the barrier, with only a fraction of the wave tunneling through it. On the other hand, perturbations with $\omega^2 > V(r_0)$ can traverse the barrier more efficiently and propagate into the adjacent regions of the spacetime. Consequently, the peak of the effective potential plays a central role in determining the scattering properties, quasinormal-mode spectrum, and greybody factors of axial gravitational perturbations.

In the case of gravitational perturbations, we will analyse the angular momentum modes that satisfy $\ell \geq 2$. We are mostly interested in the quadrupole moment. Hence, the corresponding behaviour of the effective potential ($V_{\mathrm{eff}}$) for the asymptotically flat spacetime null singularity case for $n=2,3,4$ is given in Fig.(\ref{fig1a}) and for JNW spacetime given in Fig.(\ref{fig1b}). At sufficiently large distances (such as $r_\star \to +\infty$), both curves approach zero asymptotically and resemble the Schwarzschild potential case. In contrast, as $r_\star \to -\infty$, the $n=2$ curve tends to a finite value, while the $n=3$ curve decays to zero with a slower rate as compared to the Schwarzschild spacetime. In the JMN-1 and JMN-2, the potentials are discontinuous at the boundary radius ($R_b$), as shown in Fig.(\ref{fig1c},\ref{fig1cn}) and Fig.(\ref{fig1d}), respectively.

\section{Matching Conditions at the Finite Boundary}\label{sec:5}
The Darmois-Israel junction conditions require continuity of the induced metric and extrinsic curvature across the hypersurface~\cite{Gerlach:1979rw},
\begin{equation}
[\delta Z_{\mu\nu}]=0, \qquad [\delta K_{\mu\nu}]=0,
\end{equation}
The unit normal to the hypersurface is $n_{\mu} = \{0, 1/\sqrt{g(r)},0, 0\}$ and satisfies $n_{\mu}n^{\mu}=1$. The induced metric on the matching boundary ($\Sigma$) is,
\begin{equation}
Z_{\mu\nu} = g_{\mu\nu} - n_{\mu}n_{\nu}.
\end{equation}
Since odd-parity perturbations do not induce a radial displacement of the matching hypersurface, one has $\delta n_{\mu}=0$. Consequently, $ \delta Z_{\mu\nu} = h_{\mu\nu}$.
The only nonvanishing tangential perturbation of the induced metric is
\begin{equation}
\delta Z_{t\phi} = \hat{h}_0 e^{-i \omega t} S_{\ell m}.
\end{equation}
Therefore, continuity of the induced metric implies $[\hat{h}_0]_{R_b}=0$. This provides the first odd-parity matching condition. The extrinsic curvature of the matching hypersurface is defined by
\begin{equation}
K_{ab} = z_a^{\mu} z_b^{\nu} \nabla_{\mu}n_{\nu}.
\end{equation}
Its first-order perturbation, since $\delta n_{\mu}=0$, one obtains
\begin{equation}
\delta K_{ab} = -z_a^{\mu} z_b^{\nu} \delta \Gamma^{\rho}_{\mu\nu} n_{\rho}.
\end{equation}
The only relevant axial component for the matching condition is
\begin{equation}
\delta K_{t\phi} = -\frac{\sqrt{g}}{2}
\left( i\omega \hat{h}_1 + \hat{h}_0'\right) e^{-i\omega t} S_{\ell m}.
\end{equation}
Continuity of the perturbed extrinsic curvature requires
\begin{equation}
[\delta K_{t\phi}]_{R_b}=0.
\end{equation}
Combining the continuity of the induced metric and extrinsic curvature, the odd-parity matching conditions at the finite boundary, we get 

\begin{equation}
[\Psi]_{R_b}=0,
\qquad
\left[\frac{d\Psi}{dr_*}\right]_{R_b}=0.
\end{equation}
Therefore, under regular matching conditions, both the axial master variable and its radial derivative remain continuous across the finite boundary.

Hence, the above matching conditions indicate that the discontinuity in the effective potential does not necessarily prevent wave propagation from the interior to the exterior spacetime, provided that the wave function and its appropriate derivative satisfy the matching conditions at the boundary radius \(R_b\).

\section{Boundary Conditions}\label{sec:6}

To study the quasinormal modes of the spacetime, it is important to understand the behaviour of the perturbation field near the Gravitational center. As a consequence, the causal structure near the singularity plays a crucial role in determining the physically appropriate boundary conditions.

\subsection{Null singularity case}
The singularity is located at infinite negative tortoise distance, for \(n\geq2\), $r_*\rightarrow -\infty$ as $r\rightarrow0$, similar to the behaviour of null boundaries in black-hole spacetimes. The effective potential near the origin behaves as
\begin{equation}
V_{\rm eff}(r)\sim r^{n-2}, \qquad V_{\rm eff}(r_*)
\sim
|r_*|^{-p},
\end{equation}
where, $p= \frac{n-2}{n-1}$. Therefore, for \(n>2\), the potential vanishes asymptotically near the singularity,
\begin{equation}
V_{\rm eff}\rightarrow0,
\qquad r_*\rightarrow-\infty,
\end{equation}
while for \(n=2\), it approaches a finite constant value. In both cases, the dominant near-singularity wave equation reduces to
\begin{equation}
\frac{d^2\Psi}{dr_*^2}
+\mathcal{D}^2\Psi
\simeq0.
\label{nearwave}
\end{equation}
where,
\begin{equation}
\mathcal{D}^2
=
\begin{cases}
\omega^2, & \text{for}\,\, n>2, \\[2mm]
(\omega^2 - V_0), & \text{for}\,\, n=2.
\end{cases}
\end{equation}
The general solution of Eq.~(\ref{nearwave}) is
\begin{equation}
\Psi(r_*)
=
A e^{i\mathcal{D} r_*}
+
B e^{-i\mathcal{D} r_*}.
\label{wavesol}
\end{equation}
The two independent modes correspond to outgoing and ingoing waves, respectively. To determine the physically acceptable solution, one must analyze the causal structure of the singularity. Since the singularity is future null, future-directed causal curves terminate at the singular boundary. In this sense, the singularity behaves as a one-way boundary: radiation can propagate into it, but no physical signal can emerge from it. 

\textbf{Case I:} For $n>2$ case, this situation is analogous to the event horizon of a black hole, where only ingoing modes are physically admissible. Consequently, the physically relevant near-singularity behavior is
\begin{equation}
\Psi(r_*)
\sim
e^{-i\omega r_*},
\qquad
r_*\rightarrow-\infty.
\label{ingoingbc}
\end{equation}
The quasinormal-mode problem is therefore defined by imposing the following boundary conditions: (i) For purely ingoing waves at the future null singularity,
\begin{equation}
\Psi \sim e^{-i\omega r_*},
\qquad
r_*\rightarrow-\infty,
\end{equation}
(ii) For purely outgoing waves at spatial infinity,
\begin{equation}
\Psi
\sim
e^{+i\omega r_*},
\qquad
r_*\rightarrow+\infty.
\end{equation}
These boundary conditions lead to a discrete spectrum of complex frequencies,
\begin{equation}
\omega=\omega_R-i\omega_I,
\end{equation}
which characterize damped oscillations of the spacetime. The positivity of \(\omega_I\) ensures that the perturbations decay with time, indicating linear mode stability of the geometry under axial perturbations.

\textbf{Case II:} The \(n=2\) solution differs qualitatively from the family of solutions with \(n>2\). The asymptotic form of the effective potential shows that its leading-order contribution approaches a finite constant,
\begin{equation}
V(r_*)\longrightarrow V_0,
\qquad r_*\rightarrow-\infty,
\end{equation}
where \(V_0\) depends on the perturbation sector and multipole number \(\ell\). Consequently, the asymptotic radial wave equation becomes
\begin{equation}
\frac{d^2\Psi}{dr_*^2}
+\left(\omega^2-V_0\right)\Psi=0.
\end{equation}
Unlike the Schwarzschild case, where the effective potential vanishes exponentially near the event horizon, the present geometry has a nonzero asymptotic potential at the central singularity. The corresponding asymptotic solutions are
\begin{equation}
\Psi\sim e^{\pm ikr_*},
\qquad
k=\sqrt{\omega^2-V_0}.
\end{equation}
For real frequencies with $\omega^2>V_0$, $k$ is real, and the solutions are oscillatory. In contrast, for $\omega^2<V_0$, we have $k=i\kappa$, where $\kappa=\sqrt{V_0-\omega^2}$, and the solutions become exponentially growing or decaying. Since $r_* \rightarrow -\infty$, the solution $e^{+\kappa r_*}$ decays, whereas $e^{-\kappa r_*}$ diverges. At the threshold \(\omega^2=V_0\), the asymptotic solutions are constant or linear in \(r_*\).

To formulate the quasinormal-mode problem, we impose an absorbing boundary condition at the future null singularity, consistent with the assumption that no radiation emerges from this inner boundary. For the oscillatory regime, the wave propagating toward decreasing \(r_*\) is represented by \(e^{-ikr_*}\). Accordingly, the inner boundary condition is
\begin{equation}
\Psi(r_*)\sim e^{-ikr_*},
\qquad
r_*\rightarrow-\infty,
\qquad
k=\sqrt{\omega^2-V_0}.
\label{n2ingoingbc}
\end{equation}
For real frequencies below the threshold, this prescription selects the exponentially decaying solution at the inner endpoint. For complex frequencies, as required in the QNM problem, \(k\) is generally complex and its branch must be chosen consistently by analytic continuation from the propagating-wave regime.
At spatial infinity, where the effective potential vanishes, we impose the purely outgoing-wave condition,
\begin{equation}
\Psi(r_*)\sim e^{+i\omega r_*},
\qquad
r_*\rightarrow+\infty.
\label{n2outgoingbc}
\end{equation}
The QNM frequencies are therefore determined by solving the global perturbation equation subject to the inner condition (\ref{n2ingoingbc}) and the outgoing condition (\ref{n2outgoingbc}). They are generally complex and can be written as
\begin{equation}
\omega=\omega_R-i\omega_I,
\end{equation}
where \(\omega_I>0\) corresponds to temporal damping for the time dependence \(e^{-i\omega t}\).
It is important to note that the nonzero asymptotic value of the potential changes the inner wave behaviour and, consequently, the boundary-value problem relative to the conventional black-hole QNM problem. The existence and discrete character of the resulting spectrum must be established by solving the global perturbation equation with these boundary conditions; they do not follow from the asymptotic potential alone.

The adoption of an absorbing boundary condition at the future null singularity is motivated by its causal structure. If the singularity acts as a one-way future boundary, no outgoing radiation can emerge from it, and the perturbations must satisfy a purely ingoing-wave condition at the central singularity. This treatment is conceptually related to the behaviour of weak null singularities that develop along the Cauchy horizons inside dynamical Reissner--Nordstr\"om and Kerr black holes. Previous studies have shown that such singularities can form while the metric remains continuous, even though curvature quantities become singular~\cite{Dafermos2003,DafermosLuk2025,Brady1999}. Although the present central null singularity is not necessarily identical to these inner-horizon singularities, their similar causal character provides useful motivation for investigating an absorbing boundary condition in the present spacetime.

\subsection{JNW case}
For the JNW spacetime, the curvature singularity is located at $r=b$. Near it, the tortoise coordinate behaves as
\begin{equation}
r_*=\int\Big(1-\frac{b}{r}\Big)^{-\gamma}dr\simeq\frac{b^{\gamma}(r-b)^{1-\gamma}}{1-\gamma},\qquad r\rightarrow b,
\end{equation}
where we have fixed the integration constant such that $r_*(b)=0$. Since $0<\gamma<1$, the singularity lies at a \emph{finite} tortoise distance. In contrast to the null-singularity case, it is therefore a timelike boundary of the $(t,r_*)$ plane: signals can reach it, and can also emerge from it, in finite coordinate time. The singularity is consequently not a one-way boundary, and the purely ingoing condition is not motivated by the causal structure.

\textbf{Near-singularity potential.} Close to $r=b$, hence,
\begin{equation}
V_{\rm eff}\simeq\frac{3(1-\gamma)^2}{4b^2}\Big(\frac{r-b}{b}\Big)^{2\gamma-2}
=\frac{3}{4\,r_*^2},\qquad r_*\rightarrow0^+ .
\label{VJNWnear}
\end{equation}
The coefficient $3/4$ is universal: it is independent of both $\gamma$ and $\ell$. Unlike in the null-singularity case, the potential therefore diverges at the singularity, forming an infinitely high repulsive wall. The near-singularity wave equation becomes
\begin{equation}
\frac{d^2\Psi}{dr_*^2}+\Big(\omega^2-\frac{3}{4r_*^2}\Big)\Psi\simeq0,
\end{equation}
whose general solution is
\begin{equation}
\Psi(r_*)=\sqrt{r_*}\,\big[A\,J_1(\omega r_*)+B\,Y_1(\omega r_*)\big].
\label{JNWbessel}
\end{equation}
As $r_*\rightarrow0$ the two branches behave as
\begin{equation}
\sqrt{r_*}\,J_1(\omega r_*)\sim r_*^{3/2},\qquad \sqrt{r_*}\,Y_1(\omega r_*)\sim r_*^{-1/2}.
\end{equation}

\textbf{Choice of boundary condition.} For a potential of the form $c/r_*^2$, the two local solutions are $r_*^{1/2\pm\sqrt{c+1/4}}$. The second one is square integrable near $r_*=0$ only if $\sqrt{c+1/4}<1$, i.e.\ $c<3/4$. For $c\geq3/4$ the radial operator $-d^2/dr_*^2+V_{\rm eff}$ is in the limit-point case at the singularity. There is then a unique self-adjoint extension, and the evolution of finite-energy initial data is uniquely determined without any additional boundary condition~\cite{Wald:1980,HorowitzMarolf:1995,IshibashiWald:2003}. For JNW, $c=3/4$ exactly, so the branch $r_*^{-1/2}$ is excluded because its norm diverges logarithmically. The physically admissible solution is
\begin{equation}
\Psi(r_*)\sim r_*^{3/2}\rightarrow0,\qquad r_*\rightarrow0^+ .
\label{JNWbc}
\end{equation}
This is a perfectly reflecting (Dirichlet-type) condition, as adopted in \cite{Chowdhury:2020}.

The quasinormal-mode problem for JNW is therefore defined by: (i) regularity at the singularity, Eq.~(\ref{JNWbc}); and (ii) purely outgoing waves at spatial infinity,
\begin{equation}
\Psi\sim e^{+i\omega r_*},\qquad r_*\rightarrow+\infty .
\end{equation}
This leads to a discrete set of complex frequencies $\omega=\omega_R-i\omega_I$. Because the inner boundary reflects rather than absorbs, waves trapped between the reflecting wall and the photon-sphere barrier (which exists for $\gamma>1/2$) can produce long-lived modes and echoes in the time-domain signal~\cite{Chowdhury:2020}. Decay is therefore governed by leakage through the outer barrier, not by absorption at the singularity.

\subsection{JMN-1 case}
The JMN-1 interior ($r\leq R_b$) is matched to the Schwarzschild exterior at $r=R_b=2M/M_0$. In the interior, the tortoise coordinate is
\begin{equation}
r_*=\frac{2R_b}{3M_0-2}\Big[1-\Big(\frac{R_b}{r}\Big)^{p}\Big],\quad p=\frac{3M_0-2}{2(1-M_0)},
\end{equation}
and the axial effective potential takes the exact form
\begin{equation}
V_{\rm eff}(r_*)=\frac{V_0}{(r_{0*}-r_*)^2},
\label{VJMN1}
\end{equation}
where,
\begin{equation}
    V_0=\frac{4(1-M_0)}{(3M_0-2)^2}\Big[\ell(\ell+1)-\frac{5M_0}{2}\Big], \quad r_{0*} = \frac{2R_b}{3M_0-2} \nonumber
\end{equation}
Here the integration constant is fixed by $r_*(R_b)=0$; with the normalisation of Sec.~\ref{sec:7}, where $r_*(R_b)=\bar r_*(R_b)$, $r_{0*}$ must be shifted by $\bar r_*(R_b)$. The interior wave equation is therefore solvable exactly. With $x\equiv r_{0*}-r_*$,
\begin{equation}
\Psi(x)=\sqrt{x}\,\big[c_1J_\alpha(\omega x)+c_2Y_\alpha(\omega x)\big],\quad \alpha=\sqrt{V_0+\tfrac14}.
\label{JMN1bessel}
\end{equation}
The character of the central singularity depends on whether $M_0$ is above or below $2/3$.

\textbf{Case I:} $2/3<M_0<1$. This is the regime in which the JMN-1 spacetime possesses a photon sphere and mimics a black-hole shadow. Here $p>0$ and $r_{0*}>0$, so $r_*\rightarrow-\infty$ as $r\rightarrow0$: the singularity lies at infinite negative tortoise distance, exactly as in the null-singularity case. The potential vanishes there as a power law,
\begin{equation}
V_{\rm eff}\simeq\frac{V_0}{r_*^2}\rightarrow0,\qquad r_*\rightarrow-\infty ,
\end{equation}
which is slower than the exponential fall-off near a black-hole horizon, but still negligible compared with $\omega^2$. The near-singularity equation thus reduces to Eq.~(\ref{nearwave}) with $\mathcal{D}^2=\omega^2$. Since the singular boundary can only be reached as $r_*\rightarrow-\infty$, it acts as a one-way boundary, and we impose the purely ingoing condition,
\begin{equation}
\Psi\sim e^{-i\omega r_*},\qquad r_*\rightarrow-\infty .
\end{equation}
The exact solution (\ref{JMN1bessel}) makes this condition explicit. Using the large-argument forms of $J_\alpha$ and $Y_\alpha$, we find
\begin{equation}
\Psi\simeq\sqrt{\frac{2}{\pi\omega}}\,\Big[\tfrac12(c_1-ic_2)\,e^{i\Phi}+\tfrac12(c_1+ic_2)\,e^{-i\Phi}\Big],
\end{equation}
where $\Phi=\omega x-\frac{\alpha\pi}{2}-\frac{\pi}{4}$, $e^{i\Phi}\propto e^{-i\omega r_*}$ is the ingoing wave. Removing the outgoing part requires $c_1+ic_2=0$, so the physically admissible interior solution is
\begin{equation}
\Psi_{\rm in}(r_*)=c_1\sqrt{x}\,H^{(1)}_\alpha(\omega x),\qquad x=r_{0*}-r_*,
\label{JMN1in}
\end{equation}
which holds exactly throughout the interior, not only asymptotically.

\begin{table*}[t]
\caption{Inner boundary conditions for axial perturbations. In all cases the outer condition is $\Psi\sim e^{+i\omega r_*}$ as $r_*\rightarrow+\infty$.}
\label{table:2}
\vspace{0.1cm}
\centering\small
\begin{tabular}{lcccc}
\hline\hline
Spacetime & $r_*$ at singularity & $V_{\rm eff}$ near singularity & Character & Inner boundary condition\\
\hline
Null ($n>2$) & $-\infty$ & $\sim|r_*|^{-(n-2)/(n-1)}\rightarrow0$ & one-way & $\Psi\sim e^{-i\omega r_*}$\\
Null ($n=2$) & $-\infty$ & $\rightarrow V_0$ & one-way & $\Psi\sim e^{-ikr_*}$, $k=\sqrt{\omega^2-V_0}$\\
JMN-1 ($M_0>2/3$) & $-\infty$ & $V_0/r_*^2\rightarrow0$ & one-way & $\Psi=\sqrt{x}\,H^{(1)}_\alpha(\omega x)$ (exact)\\
JMN-1 ($M_0<2/3$) & finite & $V_0/x^2\rightarrow\infty$ & timelike & $\Psi\sim x^{1/2+\alpha}\rightarrow0$\\
JMN-2 & finite & $\nu_0/x^2\rightarrow\infty$ & timelike & $\Psi\sim x^{1/2+\beta}\rightarrow0$\\
JNW & finite ($=0$) & $3/(4r_*^2)\rightarrow\infty$ & timelike & $\Psi\sim r_*^{3/2}\rightarrow0$\\
\hline\hline
\end{tabular}
\label{table:2}
\end{table*}

\textbf{Case II:} $M_0<2/3$. Now $p<0$ and $r_{0*}<0$, and $r_*\rightarrow r_{0*}$ remains finite as $r\rightarrow0$. The singularity is then timelike and, with $x\equiv r_*-r_{0*}\rightarrow0^+$, the potential (\ref{VJMN1}) diverges as $V_0/x^2$. For axial perturbations with $\ell\geq2$ one has $V_0\geq\ell(\ell+1)>3/4$, so, as in the JNW case, only the regular branch is admissible:
\begin{equation}
\Psi\sim x^{1/2+\alpha}\rightarrow0,\qquad x\rightarrow0^+ .
\end{equation}
The singularity then acts as a reflecting wall.

\textbf{Marginal case} $M_0=2/3$. Here $R_b=3M$ and $r_*=3R_b\ln(r/R_b)+{\rm const}\rightarrow-\infty$ logarithmically. The interior potential is constant,
\begin{equation}
V_{\rm eff}=V_c=\frac{\ell(\ell+1)-5/3}{27M^2}.
\end{equation}
This mirrors the $n=2$ null-singularity case: the inner condition is $\Psi\sim e^{-ikr_*}$ with $k=\sqrt{\omega^2-V_c}$, and the branch of $k$ is chosen by analytic continuation.

\textbf{Matching and outer boundary.} At $r=R_b$ the metric functions $f$, $f'$ and $g$ are continuous, while $g'$ is not. As a result, the effective potential has a finite jump,
\begin{equation}
V_{\rm eff}(R_b^+)-V_{\rm eff}(R_b^-)=-\frac{M_0(1-M_0)}{2R_b^2}.
\end{equation}
For a finite jump, $\Psi$ and $d\Psi/dr_*$ must both be continuous at $r_*(R_b)$. In the exterior, we impose the purely outgoing condition $\Psi\sim e^{+i\omega r_*}$ as $r_*\rightarrow+\infty$. Together with Eq.~(\ref{JMN1in}), this defines the QNM spectrum $\omega=\omega_R-i\omega_I$ for $2/3<M_0<1$.

\subsection{JMN-2 case}
The JMN-2 interior is matched smoothly to the Schwarzschild exterior at $R_b=2M(2-\lambda^2)/(1-\lambda^2)$, with $0<\lambda<1$. Since $R_b\geq4M>3M$, the exterior part of the potential contains no photon-sphere peak. The interior tortoise coordinate can be written in closed form,
\begin{equation}
r_*=\frac{2(2-\lambda^2)R_b}{1-\lambda^2}\,
\ln\!\left[\frac{(1+\lambda)+(1-\lambda)(r/R_b)^{\lambda}}{(1+\lambda)-(1-\lambda)(r/R_b)^{\lambda}}\right]+{\rm const}.\nonumber
\end{equation}
This tends to a \emph{finite} value $r_*^{(0)}$ as $r\rightarrow0$. As in the JNW case, the central singularity is therefore timelike and is reached at finite tortoise distance, so an absorbing condition is not motivated by the causal structure.

\textbf{Near-singularity potential.} As $r\rightarrow0$, we have
\begin{equation}
f\simeq\frac{(1+\lambda)^4}{16\lambda^2(2-\lambda^2)}\Big(\frac{r}{R_b}\Big)^{2(1-\lambda)},
\end{equation}
and,
\begin{equation}
    x\equiv r_*-r_*^{(0)}\simeq\frac{4(2-\lambda^2)}{(1+\lambda)^2}R_b^{\,1-\lambda}\,r^{\lambda}.\nonumber
\end{equation}
Since $V_{\rm eff}\propto f/r^2\propto r^{-2\lambda}\propto x^{-2}$, we obtain as $x\rightarrow0^+$, 
\begin{equation}
V_{\rm eff}\simeq\frac{\nu_0}{x^2},\quad
\nu_0=\frac{(2-\lambda^2)\,\ell(\ell+1)-(1-\lambda)(3+2\lambda)}{\lambda^2}.\nonumber
\label{VJMN2near}
\end{equation}
For example, $\nu_0\simeq99.3$, $34.0$ and $15.8$ for $\lambda=0.3$, $0.5$ and $0.7$ with $\ell=2$. The near-singularity solutions are
\begin{eqnarray}
&\Psi(x) = \sqrt{x}\,\big[A\,J_\beta(\omega x)+B\,Y_\beta(\omega x)\big]\nonumber\\ &\sim A'\,x^{1/2+\beta}+B'\,x^{1/2-\beta},\qquad \beta=\sqrt{\nu_0+\tfrac14}.\nonumber
\end{eqnarray}
For $\ell\geq2$ we have $\nu_0>3/\lambda^2>3/4$, so $\beta>1$, and the second branch is not square integrable. By the same limit-point argument as for JNW, the unique admissible behaviour is
\begin{equation}
\Psi\sim x^{1/2+\beta}\rightarrow0,\qquad x\rightarrow0^+ ,
\label{JMN2bc}
\end{equation}
i.e.\ the singularity acts as a perfectly reflecting wall. The inner boundary conditions imposed at the singularity for each spacetime, determined by the behavior of the effective potential there, are summarized in Table~\ref{table:2}.

\textbf{Matching and outer boundary.} At $r=R_b$, $f$, $f'$ and $g$ are continuous, and the potential jumps by
\[
V_{\rm eff}(R_b^+)-V_{\rm eff}(R_b^-)=-\frac{1-\lambda^2}{2R_b^2(2-\lambda^2)^2}.
\]
We require $\Psi$ and $d\Psi/dr_*$ to be continuous there and impose $\Psi\sim e^{+i\omega r_*}$ as $r_*\rightarrow+\infty$. The QNM frequencies $\omega=\omega_R-i\omega_I$ are then fixed by the regular condition (\ref{JMN2bc}) at the centre and the outgoing condition at infinity. Because the inner boundary is reflecting, the existence of a discrete spectrum and its damping rates must be determined from the global solution.

\section{Time-Domain Profile and Quasinormal Modes}\label{sec:7}
To investigate the dynamical response of the compact objects under axial gravitational perturbations, we evolve the master wave equation in the time domain. Introducing the null coordinates
\begin{equation}
    u=t-r_*, \qquad v=t+r_*,
\end{equation}
the wave equation can be written as
\begin{equation}
    4\frac{\partial^2\Psi}{\partial u\,\partial v}+V_{\rm eff}(r)\,\Psi=0 .
    \label{uvwave}
\end{equation}
Here $r_*$ is the tortoise coordinate, $dr_*=dr/\sqrt{f g}$, of each spacetime.

\begin{itemize}
\item \textbf{New class of null singularity} (integer $n$):
\begin{equation}
r_*=r+2M\ln r+\sum_{k=2}^{n}\binom{n}{k}\left(\frac{2M}{n}\right)^k\frac{r^{1-k}}{1-k}.
\end{equation}

\item \textbf{JMN-1}, interior $r\leq R_b=2M/M_0$:
\begin{equation}
    r_* = \bar{r}_*(R_b) + \frac{2R_b}{2-3M_0}\left[\left(\frac{r}{R_b}\right)^{\frac{2-3M_0}{2(1-M_0)}}-1\right],
\end{equation}
where
\begin{equation}
    \bar{r}_*(r) = r + 2M \ln\left|\frac{r}{2M} -1\right|
\end{equation}
is the Schwarzschild tortoise coordinate, which is also used for $r\geq R_b$.

\item \textbf{JMN-2}, interior $r\leq R_b=2M(2-\lambda^2)/(1-\lambda^2)$:
\begin{equation}
r_*=\bar r_*(R_b)+X\,
\ln\!\left[\lambda\,\frac{(1+\lambda)+(1-\lambda)(r/R_b)^{\lambda}}{(1+\lambda)-(1-\lambda)(r/R_b)^{\lambda}}\right].\nonumber
\label{rstarJMN2}
\end{equation}
where, $X = \frac{2(2-\lambda^2)R_b}{1-\lambda^2}$. This is continuous with the exterior at $R_b$ and finite at the singularity:
\[
r_*^{\rm s}\equiv r_*(0)=\bar r_*(R_b)+ X \ln\lambda
\]

\item \textbf{JNW}, with $b=2M/\gamma$:
\begin{equation}
r_*=\frac{b}{1-\gamma}\left(\frac{r-b}{r}\right)^{1-\gamma}\,
{}_2F_1\!\left(2,\,1-\gamma;\,2-\gamma;\,\frac{r-b}{r}\right),
\label{rstarJNW}
\end{equation}
normalised such that $r_*^{\rm s}\equiv r_*(b)=0$. The hypergeometric argument lies in $[0,1)$, so Eq.~(\ref{rstarJNW}) is numerically stable for all $r>b$.
\end{itemize}

The time evolution is performed using the characteristic integration scheme developed by Gundlach, Price, and Pullin~\cite{Gundlach:1993tp}. In this approach, the computational domain is discretized by null rectangles whose vertices are denoted by $S=(u,v)$, $E=(u,v+\Delta)$, $W=(u+\Delta,v)$, and $N=(u+\Delta,v+\Delta)$. Expanding the field in a Taylor series around the center of the null cell yields the finite-difference evolution equation
\begin{multline}
     \Psi_N = \Psi_W + \Psi_E - \Psi_S - \frac{\Delta^2}{8} \left(V_{\rm eff}(W) \Psi_W + V_{\rm eff}(E) \Psi_E \right)\\ + \mathcal{O}(\Delta^4).
\end{multline}
This method is second-order convergent and has been extensively employed in black-hole perturbation theory.

\textbf{Inner boundary on the numerical grid.} The treatment of the inner edge of the grid follows from the boundary conditions of Sec.~\ref{sec:6}.
\begin{itemize}
\item For the null-singularity family and for JMN-1 with $M_0>2/3$, the singularity lies at $r_*\rightarrow-\infty$. The grid can therefore be truncated at a large negative $r_*$, outside the causal past of the observer during the evolution time, exactly as for a black-hole horizon.
\item For JMN-2 and JNW, the singularity lies at a finite tortoise position $r_*^{\rm s}$, and the admissible solution vanishes there:
\begin{itemize}
\item JMN-2: $\Psi\sim(r_*-r_*^{\rm s})^{1/2+\beta}$;
\item JNW: $\Psi\sim r_*^{3/2}$.
\end{itemize}
We therefore restrict the grid to $r_*\geq r_*^{\rm s}$, i.e.\ $v-u\geq2r_*^{\rm s}$, and impose the reflecting condition $\Psi=0$ on the boundary line $v-u=2r_*^{\rm s}$. Because $V_{\rm eff}\propto(r_*-r_*^{\rm s})^{-2}$ there, while $V_{\rm eff}\Psi\propto(r_*-r_*^{\rm s})^{\beta-3/2}$ (JMN-2) or $r_*^{-1/2}$ (JNW) remains integrable.
\end{itemize}
For JMN-1 and JMN-2 the potential has a finite jump at $r_*(R_b)$. Since the scheme only evaluates $V_{\rm eff}$ at the grid points, no special treatment is needed, provided $\Delta$ is small compared with the scale of the potential.

\begin{figure*}
\centering
\subfigure[Null singularity spacetime]
{\includegraphics[width=85mm]{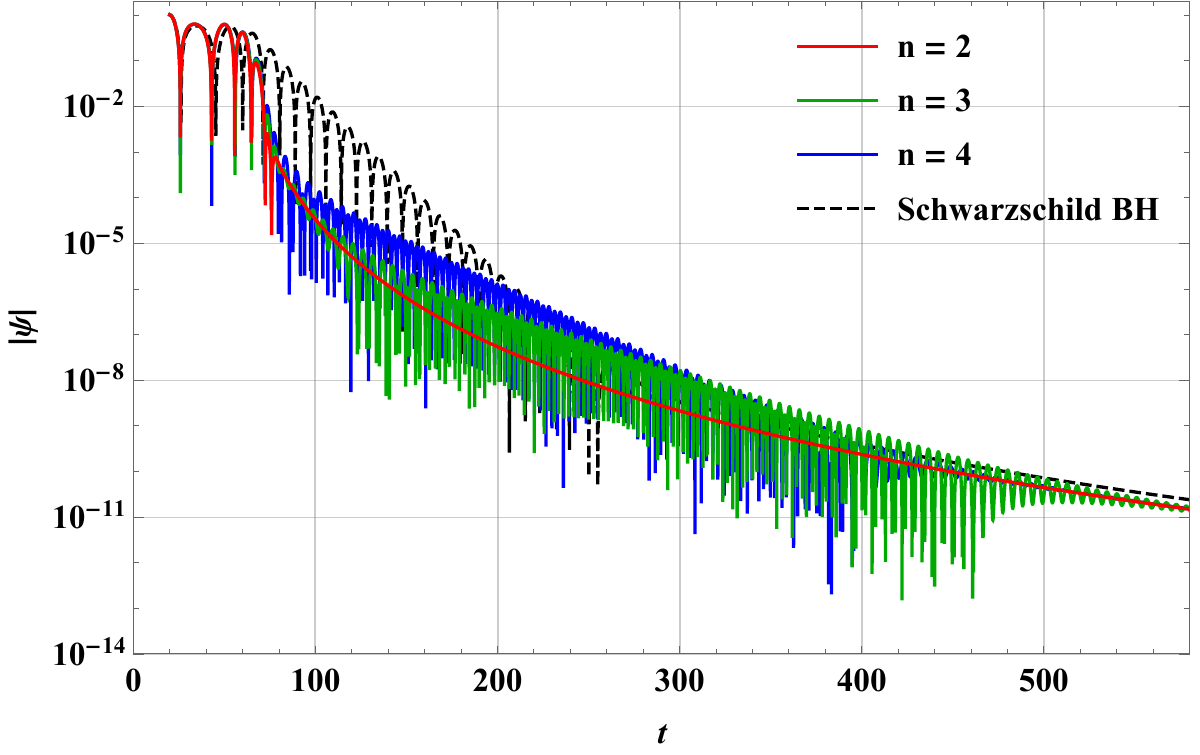}\label{fig3a}}
\subfigure[JNW spacetime]
{\includegraphics[width=85mm]{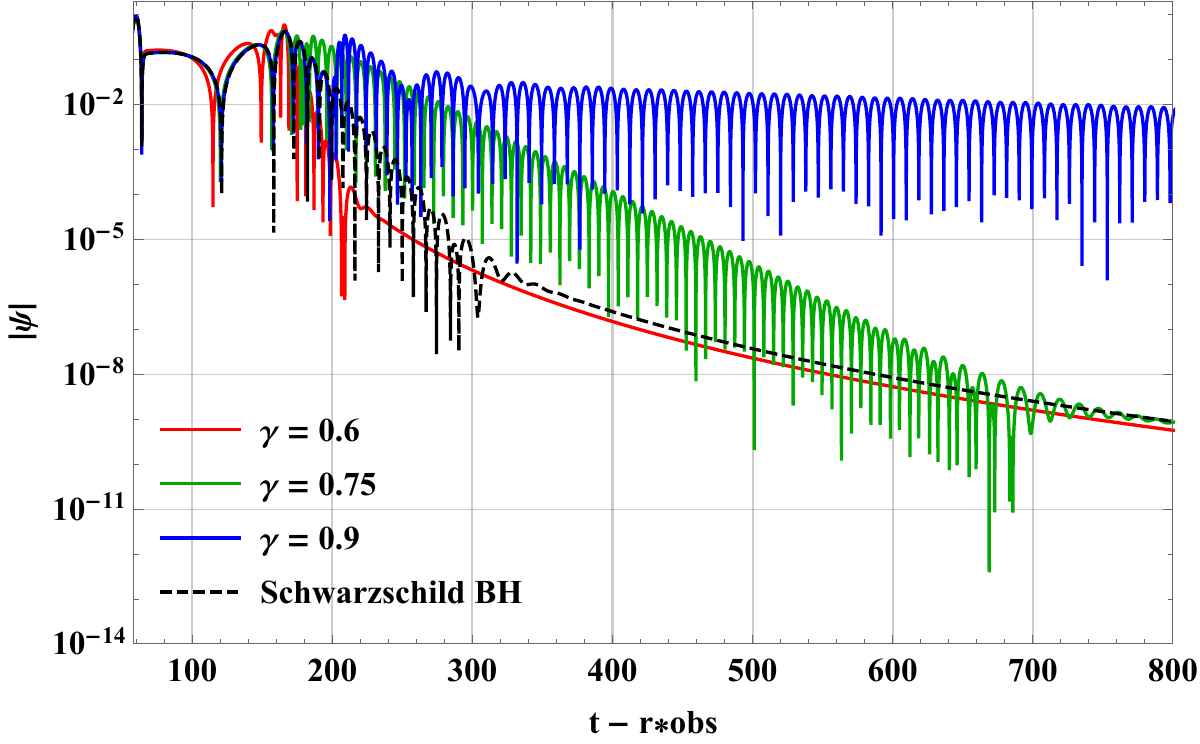}\label{fig3b}}\\
\subfigure[JMN-1 spacetime with $M_0 >2/3$]
{\includegraphics[width=85mm]{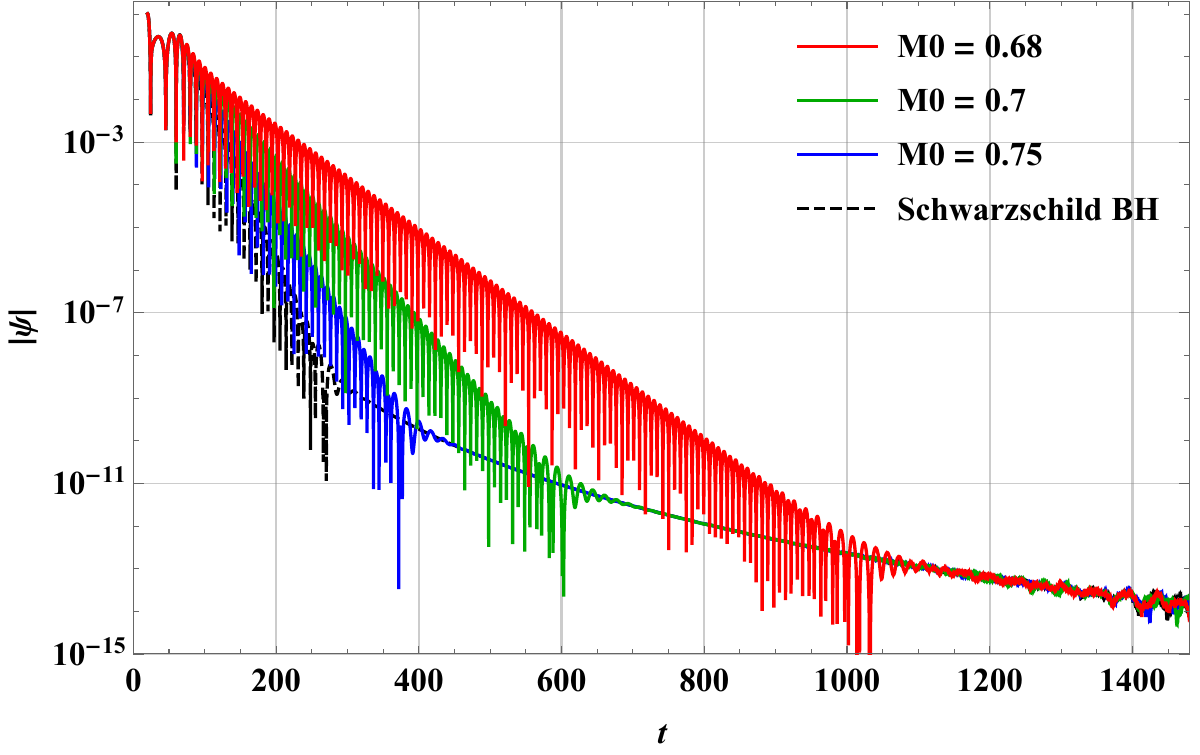}\label{fig3c}}
\subfigure[JMN-1 spacetime with $M_0 <2/3$]
{\includegraphics[width=85mm]{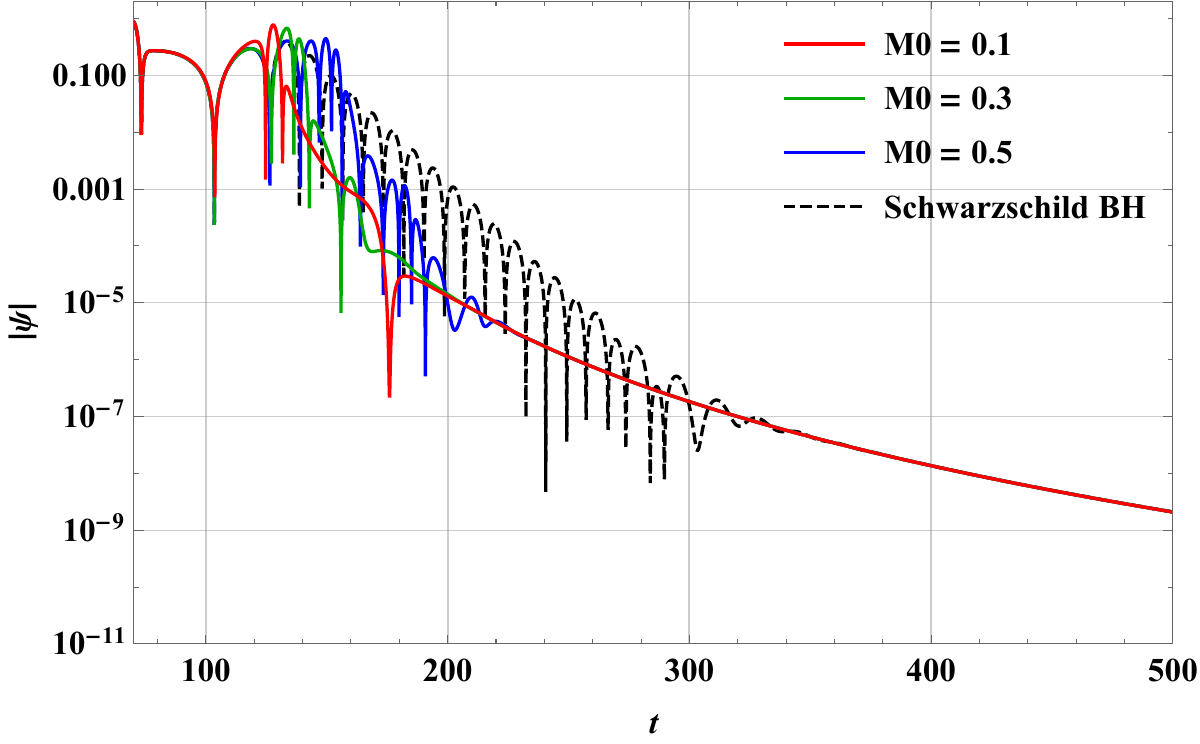}\label{fig3cn}}\\
\subfigure[JMN-2 spacetime]
{\includegraphics[width=85mm]{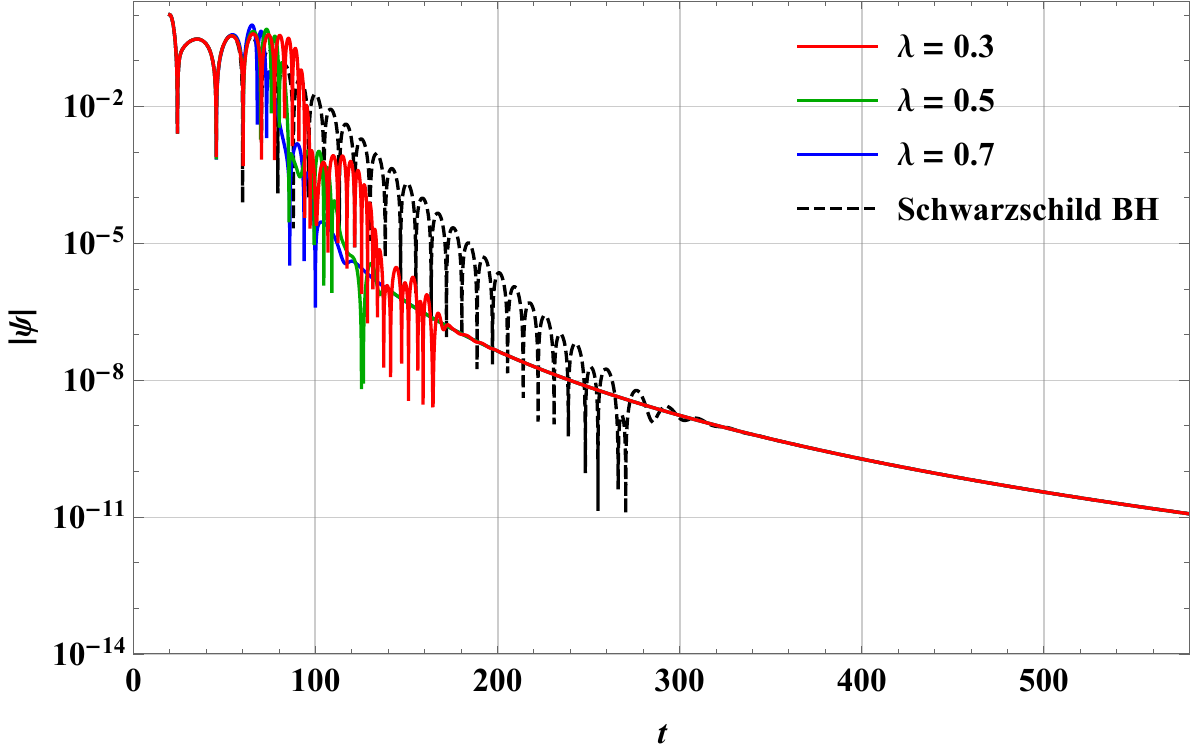}\label{fig3d}}
\subfigure[JNW echoes]
{\includegraphics[width=85mm]{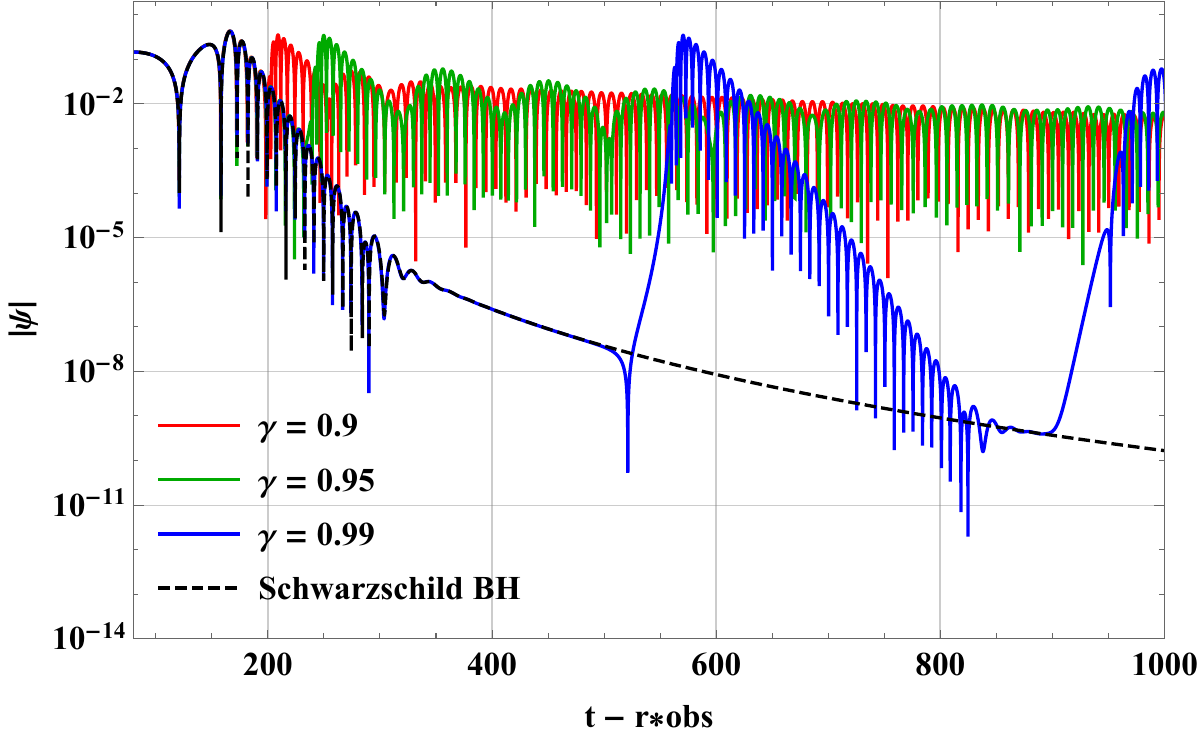}\label{fig3e}}
\caption{Semilogarithmic time-domain profiles of axial gravitational perturbations for the Schwarzschild, null-singularity, JMN-1, JMN-2 and JNW spacetimes. We set $M = 1$ and $\ell = 2$ in all panels. The observer is at $r_*^{\rm obs} = 20$, except for JMN-1 with $M_0<2/3$, where $r_*^{\rm obs} = 30$ keeps the observer outside the matter for all three values of $M_0$, and for JNW, where the observer is placed outside the outer potential barrier, $r_*^{\rm obs} = r_*^{\rm peak} + 50$. For JNW the horizontal axis is the retarded time $t - r_*^{\rm obs}$. Subtracting $r_*^{\rm obs}$ removes the travel delay to the distant observer, so that the arrival of the signal and the echo times can be compared directly. For JMN-1 (with $M_0<2/3$), JMN-2 and JNW, a reflecting ($\Psi=0$) condition is imposed at the singularity, $r_*=r_*^{\rm s}$.}\label{fig3}
\end{figure*}

The initial perturbation is specified by a Gaussian pulse along one null boundary,
\begin{equation}
    \Psi(u_0,v) = A_0\, \exp\left[-\frac{(v-v_c)^2}{2\sigma^2}\right],
\end{equation}
while the field is set to vanish on the other boundary. The subsequent evolution provides the time-domain profile measured at a fixed observer location $r_*^{\rm obs}$.

The resulting waveform generically exhibits three stages. The first is an initial transient that depends on the chosen initial data. It is followed by a damped oscillatory regime, known as the quasinormal ringing phase. During this stage the waveform is well approximated by
\begin{equation}
    \Psi(t) \simeq A\,e^{-i\omega t} = A\,e^{-\omega_I t} e^{-i\omega_R t},
\end{equation}
where $\omega=\omega_R-i\omega_I$ is the complex quasinormal frequency. The real part $\omega_R$ determines the oscillation frequency, whereas the imaginary part $\omega_I>0$ governs the damping rate. The third stage is a late-time tail. For spacetimes with a reflecting inner boundary (JMN-2, JNW), the ringing phase may additionally contain \emph{echoes}: repeated pulses produced by waves bouncing between the reflecting singularity and the potential barrier~\cite{Chowdhury:2020}. For JNW, such a barrier exists for $\gamma>1/2$.

The quasinormal frequencies are extracted from the ringdown portion of the waveform. Numerically, this can be achieved by fitting the signal to a damped sinusoid, $\Psi(t) = A e^{-\omega_I t} \cos(\omega_R t+\phi)$, or by employing Prony ~\cite{deProny1795} or matrix-pencil techniques. The extracted frequencies provide direct information about the characteristic oscillation spectrum of the underlying geometry and serve as an important probe of its stability. The time-domain analysis therefore offers a complementary approach to frequency-domain calculations, revealing simultaneously the transient response, the quasinormal ringing, and the late-time behaviour of the perturbed system.

\subsection{Asymptotic Structure of the Effective Potential and Late-Time Behaviour}
The effective potential has two ends, and their roles are different.

\textbf{Outer end, $r_*\rightarrow+\infty$:} All five spacetimes considered here are asymptotically flat with mass $M$:
\begin{itemize}
\item JMN-1 and JMN-2 are exactly Schwarzschild for $r>R_b$;
\item null-singularity family: $f=(1+2M/(nr))^{-n}=1-2M/r+\mathcal{O}(r^{-2})$;
\item JNW: $f=(1-b/r)^{\gamma}=1-2M/r+\mathcal{O}(r^{-2})$, since $\gamma  b=2M$.
\end{itemize}
Hence, at large distances,
\begin{equation}
V_{\rm eff}\simeq\frac{\ell(\ell+1)}{r_*^2}\Big[1+\mathcal{O}\Big(\frac{M\ln r_*}{r_*}\Big)\Big],\qquad r_*\rightarrow+\infty,
\end{equation}
as for the Schwarzschild Regge--Wheeler potential. In the Schwarzschild case, backscattering off this far-zone potential produces the inverse-power Price tail $\Psi\sim t^{-(2\ell+3)}$ at a fixed observer~\cite{Price:1972pw,Gundlach:1993tp}.

\textbf{Inner end:} The spacetimes differ qualitatively near the singularity:
\begin{itemize}
\item \emph{Null-singularity family:}
\begin{equation}
V_{\rm eff}(r_*) \sim |r_*|^{-p},\qquad p=\frac{n-2}{n-1},\qquad r_*\rightarrow-\infty .
\end{equation}
Therefore $0\leq p<1$ for all $n\geq2$, with $\lim_{n\rightarrow\infty}p=1^{-}$. For $n=2$ ($p=0$), the potential tends to the constant $V_0=[\ell(\ell+1)-2]/M^2$. For $n\geq3$ it decays more slowly than $|r_*|^{-1}$, much more slowly than the exponential fall-off of the Regge--Wheeler potential near a horizon. The inner part of the potential is therefore of long-range type~\cite{Ching:1995kb}.
\item \emph{JMN-1} ($M_0>2/3$): $V_{\rm eff}=V_0/(r_{0*}-r_*)^2$, an inverse-square potential as $r_*\rightarrow-\infty$.
\item \emph{JMN-2 and JNW:} $V_{\rm eff}\rightarrow+\infty$ as $(r_*-r_*^{\rm s})^{-2}$ at a finite $r_*^{\rm s}$, i.e.\ a reflecting wall.
\end{itemize}

Since the far-zone potential is Schwarzschild-like in all cases, the inner structure mainly controls how the waves are reflected or absorbed near the centre. It thereby determines the quasinormal ringing, the possible echoes, and the time at which the late-time tail becomes visible. Whether, and how, the inner long-range potential modifies the tail exponent must be established from the numerical profiles in Fig.~\ref{fig3}. For instance, a constant inner potential ($n=2$) totally reflects low-frequency waves with $\omega^2<V_0$, and low frequencies are precisely those that dominate the late-time signal.

\subsection{Frequency Extraction and Stability Analysis}\label{sec:8}
To extract the characteristic quasinormal frequencies from the time-domain waveform, we employ the Prony method~\cite{deProny1795}. During the ringdown phase, the perturbation field can be represented as a finite sum of damped exponentials,
\begin{equation}
    \Psi(t)=\sum_{k=1}^{N_p} C_k e^{-i\omega_k t},
\end{equation}
where $C_k$ are complex amplitudes, $\omega_k$ denote the quasinormal frequencies, and $N_p$ is the number of modes retained. The numerical waveform is sampled at equally spaced time intervals $\Delta t$ and fitted to the above form over a time window dominated by quasinormal ringing. The Prony algorithm determines the complex parameters $z_k=e^{-i\omega_k\Delta t}$, from which the frequencies are obtained through $\omega_k=\frac{i}{\Delta t}\ln z_k$. This procedure simultaneously yields the oscillation frequencies, damping rates and excitation amplitudes of the dominant modes. 

\begin{table}[h!]
\caption{Fundamental quasinormal mode frequencies (in units of $M$) for axial gravitational perturbations with $\ell=2$, extracted with the Prony method. The last column gives the square root of the height of the potential barrier (for JMN-1 with $M_0>2/3$, its value at $R_b^-$), for comparison with $\omega_R$. A dash means that the potential has no barrier and the time-domain signal shows no quasinormal ringing.}
\label{table:3}
\begin{tabular}{lcc}
	\hline \hline
	\rule[-1ex]{0pt}{3.5ex} Spacetime & $\omega M$ & $M\sqrt{V_{\rm max}}$ \\
	\hline
	\rule[-1ex]{0pt}{3.5ex} Schwarzschild & $0.37367 - 0.08896\, i$ & $0.389$ \\
	\hline
	\rule[-1ex]{0pt}{3.5ex} JMN-1 ($M_0=0.1$) & -- & -- \\
	\rule[-1ex]{0pt}{3.5ex} JMN-1 ($M_0=0.3$) & -- & -- \\
	\rule[-1ex]{0pt}{3.5ex} JMN-1 ($M_0=0.5$) & -- & -- \\
	\rule[-1ex]{0pt}{3.5ex} JMN-1 ($M_0=0.68$) & $0.38431 - 0.02819\, i$ & $0.399$ \\
	\rule[-1ex]{0pt}{3.5ex} JMN-1 ($M_0=0.7$) & $0.375847 - 0.0442306\, i$ & $0.395$ \\
	\rule[-1ex]{0pt}{3.5ex} JMN-1 ($M_0=0.75$) & $0.36763 - 0.06515\, i$ & $0.381$ \\
	\hline
	\rule[-1ex]{0pt}{3.5ex} Null singularity ($n=2$) & -- & -- \\
	\rule[-1ex]{0pt}{3.5ex} Null singularity ($n=3$) & $1.15333 - 0.0317865\, i$ & $1.155$ \\
	\rule[-1ex]{0pt}{3.5ex} Null singularity ($n=4$) & $0.99737 - 0.04337\, i$ & $1.000$ \\
	\hline
	\rule[-1ex]{0pt}{3.5ex} JMN-2 ($\lambda=0.3$) & -- & -- \\
	\rule[-1ex]{0pt}{3.5ex} JMN-2 ($\lambda=0.5$) & -- & -- \\
	\rule[-1ex]{0pt}{3.5ex} JMN-2 ($\lambda=0.7$) & -- & -- \\
	\hline
	\rule[-1ex]{0pt}{3.5ex} JNW ($\gamma=0.6$) & -- & -- \\
	\rule[-1ex]{0pt}{3.5ex} JNW ($\gamma=0.75$) & $0.453262 - 0.036952\, i$ & $0.419$ \\
	\rule[-1ex]{0pt}{3.5ex} JNW ($\gamma=0.9$) & $0.2076 - 1.2\times10^{-5}\, i$\,$^{a}$ & $0.397$ \\
	\hline \hline
\end{tabular}

\vspace{1ex}
\raggedright\footnotesize{$^{a}$ Least-damped mode trapped between the reflecting singularity and the outer barrier.}
\end{table}

To extract the fundamental quasinormal-mode frequencies, we select a different time window for each spacetime:
\begin{itemize}
\item $80<t<200$ for Schwarzschild;
\item $100<t<400$ for JMN-1;
\item $150<t<350$ for the null-singularity spacetime;
\item $150<t<400$ for JNW.
\end{itemize}
Figure~\ref{fig3a} shows the time evolution of axial gravitational perturbations with $\ell=2$ in the null-singularity spacetime for $n=2$, $3$ and $4$, together with the Schwarzschild black hole of the same mass. The profiles for $n=3$ and $n=4$ have three stages: an initial burst set by the shape of the initial pulse, a long quasinormal ringing phase, and a late-time power-law tail. The ringing is very different from the Schwarzschild case. The frequencies, $\omega M = 1.15333 - 0.03179\,i$ for $n=3$ and $0.99737 - 0.04337\,i$ for $n=4$, are about three times the Schwarzschild value, and the damping rates are two to three times smaller as shown in Table \ref{table:3}. As a result, the signal oscillates for much longer before the tail takes over. Larger $n$ lowers the oscillation frequency and speeds up the decay, so the null-singularity signal moves towards the Schwarzschild behaviour. In each case the real part of $\omega$ lies close to $\sqrt{V_{\rm max}}$, which shows that the ringing is set by the peak of the potential barrier. For $n=2$ the effective potential has no barrier, so the incoming pulse produces no quasinormal ringing and the signal goes straight into the tail. For all three values of $n$ the late-time tail approaches the Price law $\psi \sim t^{-(2\ell+3)} = t^{-7}$, the same as for the black hole. No profile grows in time, so the null-singularity spacetime is stable under axial gravitational perturbations.

Figure~\ref{fig3b} shows the time-domain profiles for the JNW spacetime with $\gamma = 0.6$, $0.75$ and $0.9$. Unlike the null-singularity case, the JNW singularity is timelike and lies at a finite tortoise coordinate. Near it the potential behaves as $3/[4(r_*-r_{*0})^2]$, so it acts as a perfectly reflecting wall. The form of the signal therefore depends on whether the potential has a barrier outside the singularity. For $\gamma = 0.6$ there is no barrier: the pulse is reflected from the singularity and decays without oscillating. For $\gamma = 0.75$ a barrier forms and the signal shows clear quasinormal ringing with $\omega M = 0.453262 - 0.036952\,i$ as shown in \ref{table:3}. Its frequency is higher than the Schwarzschild one and its damping rate less than half as large. For $\gamma = 0.9$ a potential well opens between the reflecting singularity and the outer barrier. Waves trapped in this well leak out very slowly, which gives very long-lived modes, $\omega M = 0.2076 - 1.2\times10^{-5}\,i$ and $0.3505 - 0.0025\,i$. Their real parts lie well below $\sqrt{V_{\rm max}} \simeq 0.397$, which identifies them as trapped modes rather than modes associated with the top of the barrier. As $\gamma \to 1$ the barrier moves outward and the cavity grows. Figure~\ref{fig3e} shows this for $\gamma = 0.99$. The prompt ringdown, $\omega M \simeq 0.3744 - 0.0889\,i$, is almost the same as for Schwarzschild, because it is produced by the outer barrier, which closely resembles the Schwarzschild one. It is followed by a train of echoes separated by $\Delta t \simeq 415M$, about twice the light-travel time across the cavity. The echoes are therefore a clear sign of the reflecting singularity that a black hole does not have. In all cases the signal stays bounded and decays, so the JNW spacetime is stable under axial perturbations.

The JMN-1 spacetime behaves differently above and below $M_0 = 2/3$. Figure~\ref{fig3c} shows the case $M_0 > 2/3$ for $M_0 = 0.68$, $0.70$ and $0.75$. Here $R_b < 3M$, the singularity lies at $r_* \to -\infty$, and the potential has a barrier just inside the matching radius $R_b$. The profiles ring with $\omega M = 0.38431 - 0.02819\,i$, $0.375847 - 0.044231\,i$ and $0.36763 - 0.06515\,i$, respectively. The real parts stay close to the Schwarzschild value, but the damping rates are smaller. As $M_0$ decreases towards $2/3$, the barrier gets higher and the damping rate drops to about one third of the Schwarzschild value. As a result, the ringing for $M_0 = 0.68$ lasts much longer than for the black hole. To check the late-time behaviour, we carried the evolution to $t \simeq 2950$ in extended-precision arithmetic. The tail appears at $t \approx 400$, $700$ and $1100$ for $M_0 = 0.75$, $0.70$ and $0.68$, respectively. It then lies on top of the Schwarzschild tail, and its local exponent goes from $-7.14$ to $-7.07$, consistent with the Price law $t^{-7}$.

Figure~\ref{fig3cn} shows the case $M_0 < 2/3$ for $M_0 = 0.1$, $0.3$ and $0.5$. Now $R_b > 3M$, so the exterior Schwarzschild potential has no peak and the interior potential rises steadily towards the centre. The singularity becomes timelike and lies at a finite $r_{*0}$. Near it, $V \simeq c/(r_*-r_{*0})^2$ with $c > 3/4$, so it acts as a reflecting wall. The incoming pulse is reflected back to the observer without any quasinormal ringing, and the signal then goes into a tail that is indistinguishable from the Schwarzschild tail and approaches $t^{-7}$. The JMN-1 spacetime is therefore stable for all values of $M_0$. Whether it rings is decided by whether the matching radius lies inside or outside the Schwarzschild photon sphere.

Figure~\ref{fig3d} shows the time-domain profiles for the JMN-2 spacetime with $\lambda = 0.3$, $0.5$ and $0.7$. As in the JNW case, the central singularity is timelike, and the potential diverges there as $\nu_0/(r_*-r_{*0})^2$ with $\nu_0 \geq 3/4$, so it reflects incoming waves completely. For these values of $\lambda$ the effective potential has no barrier outside the singularity. As a result, none of the profiles shows quasinormal ringing. The initial pulse is reflected by the steeply rising potential, and the signal then decays into a power-law tail approaching $t^{-7}$, the same as for the Schwarzschild black hole. The JMN-2 signal looks like the JMN-1 signal for $M_0 < 2/3$. In both, the lack of a barrier means that no characteristic oscillation frequency appears. No growing mode is found, so the JMN-2 spacetime is stable under axial gravitational perturbations.

As the last column of Table~\ref{table:3} shows, $\omega_R$ is close to $\sqrt{V_{\rm peak}}$ in each case, as expected for the fundamental mode associated with the top of the potential barrier. The $n=3$ potential has a much higher barrier ($V_{\rm peak}\simeq1.33/M^2$ at $r\simeq0.34M$) than Schwarzschild ($0.151/M^2$), which explains its large $\omega_R$. For JMN-1, the relevant peak is the interior value just inside $R_b$, which lies slightly above the Schwarzschild peak.

The two spacetimes with a timelike, reflecting singularity behave differently. For JMN-2 ($\lambda=0.5$), the matching radius $R_b\simeq4.67M$ lies outside the Schwarzschild photon sphere, and the effective potential decreases monotonically from the reflecting wall at the centre to zero at infinity. There is therefore no barrier, and no quasinormal ringing phase appears in Fig.~\ref{fig3d}. The initial pulse is reflected once from the singularity, and the signal then decays as a power law: the local exponent decreases in magnitude from $-7.8$ to $-7.3$ over $200<t<780$, approaching the Price-law value $-(2\ell+3)=-7$. Since no damped oscillation is present, the Prony method does not return a stable frequency, and no QNM is listed for JMN-2 in Table~\ref{table:3}.

\section{Conclusion}
\label{result}
We have studied axial (odd-parity) gravitational perturbations of static, spherically symmetric spacetimes with a central singularity. Our sample comprises a new one-parameter class of null-singularity spacetimes, $f=g=(1+2M/(nr))^{-n}$ with $n\geq2$, the JMN-1 and JMN-2 interiors matched to Schwarzschild, and the JNW spacetime. Our main conclusions are as follows:

\begin{enumerate}
\item \textbf{A common master equation:} For anisotropic-fluid backgrounds, assuming the anisotropy direction is unaffected by the perturbation, axial perturbations do not excite fluid motion at $\omega\neq0$, and $\delta T^{\rm odd}_{\mu\nu}=P_t h_{\mu\nu}$. Axial perturbations of all the spacetimes considered then obey a single master equation, valid for arbitrary $f$, $g$ and $z$. Using the background field equations, the effective potential depends on the metric functions alone. For JMN-1 and JNW it reproduces the potentials of \cite{Shaikh:2026} and~\cite{Chowdhury:2020}. For the scalar-field-supported JNW geometry, the matter terms cancel identically, consistent with $\delta R_{\mu\nu}=0$.

\item \textbf{Boundary conditions follow the causal structure:} When the singularity lies at $r_*\rightarrow-\infty$ (null singularities with $n\geq2$, and JMN-1 with $M_0>2/3$), it behaves like a horizon, and a purely ingoing condition is natural. For JMN-1, the interior solution is known exactly in terms of Hankel functions. When the singularity is timelike (JMN-2, JNW, and JMN-1 with $M_0<2/3$), the potential diverges as $c/r_*^2$ with $c\geq3/4$. The finite-energy requirement then selects a unique, regular solution, so the singularity acts as a perfectly reflecting wall and no ad hoc boundary condition is needed.

\item \textbf{No instabilities:} In all time-domain evolutions, the perturbations decay and we found no growing mode. Within the axial sector, for $\ell=2$ and the parameter values studied, this supports the linear stability of these geometries. The polar(even-parity) perturbations of such geometries, which couple to the perturbations of the matter will be studied elsewhere.

\item \textbf{Quasinormal ringing tracks the potential barrier:} Damped quasinormal ringing appears exactly in those cases whose effective potential has an outer barrier. In each case $\omega_R\simeq\sqrt{V_{\rm peak}}$ to within about $8\%$:
\begin{itemize}
\item JMN-1 ($M_0=0.7$): $\omega M=0.3758-0.0442\,i$. The real part is close to the Schwarzschild value, $0.3737-0.0890\,i$, but the damping rate is about half.
\item Null singularity ($n=3$): $\omega M=1.1533-0.0318\,i$. The barrier is much higher ($V_{\rm peak}\simeq1.33/M^2$ at $r\simeq0.34M$, close to the photon sphere $r_{\rm ph}=M/3$), so the oscillation frequency is about three times higher than for Schwarzschild, while the damping is the weak.
\item JNW ($\gamma=0.75$): $\omega M=0.4533-0.0370\,i$. The damping is about $2.4$ times weaker than for Schwarzschild, consistent with the absence of absorption at the reflecting singularity.
\end{itemize}
When the potential has no barrier, no ringing phase appears and no QNM can be extracted:
\begin{itemize}
\item The $n=2$ null singularity, whose potential decreases monotonically from $[\ell(\ell+1)-2]/M^2$ at the singularity;
\item For $\ell=2$ the JNW potential has no barrier for $\gamma<\gamma_c\simeq0.671$; it decreases monotonically from the singularity and the signal shows no quasinormal ringing. A barrier and a potential well appear only for $\gamma>\gamma_c$.
\item JMN-1 (with $M_0<2/3$) and JMN-2, whose matching radius lies outside $3M$.
\end{itemize}
After the initial burst and a single reflection from the wall for JMN-2, the signal decays as a power law. The horizonless geometries with a barrier generically ring longer than a Schwarzschild black hole of the same mass. This is a potential observational signature.

\item \textbf{Late-time tails:} All the spacetimes are asymptotically flat with mass $M$, so the far-zone potential is Schwarzschild-like. Consistently, the late-time signal approaches the Price law $\Psi\sim t^{-(2\ell+3)}$ for $n=2$, $n=3$ and JMN-2. The local exponents approach $-7$ for $\ell=2$, and the convergence is slow because of logarithmic corrections. The structure near the singularity, such as the long-range inner potential of the null-singularity family or the reflecting wall, affects the ringing and the time at which the tail emerges, but not the tail exponent.
\end{enumerate}
Finally, curvature grows without bound near the singular boundary, so quantum effects are expected to become important there. Our classical results provide a starting point for studying quantum fields and possible quantum-gravitational effects near null and timelike naked singularities.
  
\begin{acknowledgments}
This research was supported in part by the International Centre for Theoretical Sciences (ICTS) for participating in the program - Summer School on Gravitational-Wave Astronomy 2026 (code: ICTS/SSGWA2026/07).
\end{acknowledgments}

\end{document}